%% file: acmmanuscript.tex
\DocumentMetadata{
 pdfversion=2.0,pdfstandard=ua-2,
 testphase=latest,
 tagging=on,
 tagging-setup={math/setup=mathml-SE},
 lang = en
 }
\documentclass[manuscript,screen]{acmart}
\AtBeginDocument{%
  }

\usepackage{type1cm}

\usepackage[T1]{fontenc}

\usepackage{graphicx}
\usepackage{subcaption}
\usepackage{amsmath}
\usepackage{booktabs}
\usepackage{multirow}
\usepackage{tabularx}
\usepackage{enumitem}
\usepackage[bottom]{footmisc}%

\newif\ifcomments
\commentstrue

\acmJournal{TSAS}

\begin{document}

\title{Is Point-of-Interest Recommendation Research Using the Right Data?}

\author{Linus W. Dietz}
\email{linus.dietz@kcl.ac.uk}
\orcid{0000-0001-6747-3898}
\affiliation{%
  \institution{King’s College London}
  \city{London}
  \country{United Kingdom}
}

\author{Pablo Sánchez}
\email{psperez@icai.comillas.edu}
\orcid{0000-0003-1792-1706}
\affiliation{%
  \institution{Instituto de Investigación Tecnológica (IIT), Universidad Pontificia Comillas}
  \city{Madrid}
  \country{Spain}
} 

\author{Alejandro Bellogín}
\email{alejandro.bellogin@uam.es}
\orcid{0000-0001-6368-2510}
\affiliation{%
  \institution{Universidad Autónoma de Madrid}
  \city{Madrid}
  \country{Spain}}

\renewcommand{\shortauthors}{Dietz et al.}

\begin{abstract}
Point-of-interest (POI) recommenders help users decide which landmarks, restaurants, and other venues to visit.
They are typically developed on mobility data sets derived from location-based social networks or online review platforms.
However, none of these data sets was collected for this purpose.
Their coverage, user base, and the kinds of interactions they record are shaped by the platform that produced them.
For instance, online reviews are mostly written after great or awful experiences.
To expose the problem, we analyze six data sets widely used in travel planning or POI recommendation and separate the check-ins of travelers from those of locals with a simple, universal heuristic.
We find that coverage is uneven: only a handful of destinations (i.e., metropolitan areas), almost all in North America, Europe, and Asia, pass one million interactions.
The share of travelers in a destination depends more on the platform than on the place, and it hardly changes with the season.
Travelers leave sparser and spatially tighter traces than locals, and this difference between user groups outweighs the effect of how touristic a destination is.
Common $k$-core preprocessing shifts the balance further toward locals and, when applied per destination, removes nearly all travelers.
Validating the share of travelers among each destination's users against official visitor statistics for 110 destinations yields only weak to moderate rank correlations, and the best-matching data set differs by continent.
Taken together, these data sets offer a partial, platform-dependent picture of user behavior.
We recommend that POI recommendation studies report who is in their data, treat travelers and locals separately, and be aware of the pitfalls of the data sets until more representative data becomes available.
\end{abstract}



\maketitle

\section{Introduction}
\label{sec:introduction}

During the past decades, the point-of-interest (POI) recommendation problem has been a major topic in the recommender systems community~\cite{DBLP:journals/csur/SanchezB22,DBLP:journals/jitt/WangHJ25}.
POI recommenders support users in deciding which places to visit, such as landmarks, restaurants, or shops.
In recommendation experiments, this is typically framed as a prediction task over human mobility: based on the places a user has visited, a model predicts those the user will want to visit.
However, the interactions between users and venues that such models learn from were not collected for this purpose.
Instead, researchers rely on a small set of public data sets that stem from three kinds of online platforms: location-based social networks (LBSNs) such as Foursquare and Gowalla, where users check in at venues; review platforms such as Yelp and Google Maps; and photo-sharing sites such as Flickr, where photos can be tagged with geographic coordinates.
Each interaction places a user at a location at a point in time, so these data sets are records of human mobility. For example, Gowalla and Brightkite were first collected for a study of user movement in LBSNs~\cite{DBLP:conf/kdd/ChoML11}.
Throughout this paper, we refer to all these interactions as \emph{check-ins}.

However, the information contained in the best-known publicly available data sets is usually outdated, extremely sparse, and, by its very nature, incomplete, since an interaction is recorded only when a user chooses to check in, write a review, or share a photo~\cite{BelloginDietzRicciSanchez2026}.
What is recorded also depends on the platform: each one encourages certain interactions~\cite{DBLP:conf/icwsm/WangSZZ16}, which introduces geographical, behavioral, and population biases~\cite{DBLP:journals/ncs/YabeLTLGM24}, so the data is not always an appropriate representation of real human mobility~\cite{DBLP:journals/tsas/ZuflePWCKAKHD24}.
Moreover, these predominantly Western platforms have been adopted unevenly across the globe~\cite{Gupta2022}.
As a consequence, only a few cities where the data suffices to train a recommender are repeatedly analyzed, with other destinations relying on patterns transferred from a few well-covered places.

POI recommendation is closely linked to tourism.
POIs include the attractions and services used during a trip, such as monuments, museums, parks, and restaurants, and recommending them supports both the planning of a trip and the decisions made while visiting a destination~\cite{DBLP:journals/jitt/WangHJ25}.
Travelers are therefore a core audience of POI recommenders.
The data sets, however, should not be considered tourism data by default: their check-ins are generated by both travelers and locals, and some of them are made at transportation hubs or residences that provide no touristic value \cite{DBLP:journals/tist/YangZQ16}.
Depending on their role, users potentially generate very different mobility patterns and have different preferences.
Locals tend to follow daily and weekly routines and interact with places spread across the city, whereas travelers move within smaller and more concentrated areas~\cite{Vu03042021,DBLP:journals/comcom/FerreiraSL20,DBLP:journals/ijgi/BarrenaHerranMG25a}.
These differences affect the performance of recommendation models, yet most approaches in the literature ignore the heterogeneous relationships that users have with a destination~\cite{DBLP:journals/csur/SanchezB22}.
In fact, even the distinction between travelers and locals is an oversimplification, as each group comprises several types of users~\cite{Dietz2020,DBLP:conf/um/SanchezD22}.

How the data sets are used adds to the problem.
When a novel POI recommendation model is proposed, most researchers analyze its performance following the standard machine learning paradigm: the data set is preprocessed, and the model is trained on one part of it and validated on previously unseen data.
The standard preprocessing step is a $k$-core filter, which removes all users and POIs with fewer than $k$ interactions, commonly five or ten, because they leave a collaborative filtering model too little to learn from, leading to the cold-start problem~\cite{DBLP:journals/tois/QinWJLZ24,DBLP:conf/sigir/Wang0WFC19,DBLP:conf/recsys/WangHJ25}.
Such a filter is not neutral if the users of a data set differ in how many interactions they leave.
A traveler on a short trip can hardly record as many check-ins in a destination as a local does over months or years, so a filter on the number of interactions may remove one group far more than the other.
The concern is greatest when a model is trained and evaluated on a single destination, as is common in POI recommendation~\cite{DBLP:journals/csur/SanchezB22}, because only interactions within that destination then count toward $k$.

In a recent reflection article, we assessed the state of POI recommendation research qualitatively and identified shortcomings in its data sets, algorithms, and evaluation methods, among them the lack of standardized benchmark data sets and the inadequate treatment of biases in user behavior~\cite{BelloginDietzRicciSanchez2026}.
Building on this qualitative analysis, in this paper we quantitatively analyze the challenges around POI recommendation data sets and the common practices of using them.
Previous quantitative work has shown that the characteristics of a data set shape the performance of POI recommenders~\cite{Dietz2025Understanding} and that travelers and locals each fall into several types of users~\cite{DBLP:conf/um/SanchezD22}.
The main contribution of this work is a generalized analysis, across data sets and destinations, of whose mobility the data records: which destinations the data sets cover, how the data of travelers differ from that of locals, and what remains of either group after preprocessing.
Our goal is therefore to investigate whether the data sets used for POI recommendation are fit for that purpose, and to highlight how they differ.
We pursue this goal through the following research questions:

\begingroup
\renewcommand{\theenumi}{RQ\arabic{enumi}}%
\renewcommand{\labelenumi}{\textbf{\theenumi:}}%
\settowidth{\leftmargini}{\textbf{RQ1:}\hspace{\labelsep}}%
\begin{enumerate}
    \item\label{rq:coverage} How well do POI recommendation data sets cover the world's destinations?
    \item\label{rq:characteristics} Do data characteristics differ more between travelers and locals or between touristic and residential destinations?
    \item\label{rq:preprocessing} How does $k$-core filtering change the balance between travelers and locals?
\end{enumerate}
\endgroup

To answer these questions, we analyze six data sets used in POI recommendation research, which represent the three kinds of platforms: YFCC100M from the photo-sharing site Flickr; Gowalla, Brightkite, and Foursquare from LBSNs; and Yelp and Google Local from review platforms.
This paper makes four contributions.
First, we define a universal region model that partitions the world into 14,418 metropolitan areas and assigns every check-in of every data set to one of them, which makes destinations comparable across data sets, and we use it to map the global coverage of each data set.
Second, we separate travelers from locals in all six data sets with a simple, universal heuristic that works on sparse interaction data, and compare the check-in behavior and the data characteristics of the two groups across platforms, types of destinations, and seasons.
Third, we measure how $k$-core filtering, applied to a whole data set or to each destination separately, changes the balance between the two groups.
Fourth, we provide an interactive dashboard through which readers can explore the data sets, destinations, and user groups beyond the results reported here.
In addition, we validate the traveler shares that result from the heuristic against official tourism statistics for 110 destinations.
Taken together, our results show that a model naively trained on these data sets learns mostly from locals in a few well-covered destinations.
We hope that the evidence in this paper raises the community's awareness of the pitfalls of POI recommendation data sets and helps to improve the scientific standards of the field.

The remainder of this paper is structured as follows.
\autoref{s:rw} places the work in the literature on POI recommendation, the analysis of LBSN data, and the characterization of travelers and locals.
\autoref{sec:methods} introduces the six data sets, the region model that defines destinations, the method to separate travelers from locals, the data characteristics and the $k$-core preprocessing through which we compare the two groups, and the interactive dashboard.
\autoref{sec:results} examines the global coverage of the data sets (\ref{rq:coverage}), contrasts the check-in behavior of travelers and locals and compares their data characteristics (\ref{rq:characteristics}), measures how $k$-core preprocessing affects the two groups (\ref{rq:preprocessing}), and validates the resulting traveler shares against official tourism statistics.
\autoref{sec:discussion} discusses the main findings and the implications for training and evaluating POI recommenders, and \autoref{sec:conclusions} concludes the paper.

\section{Related Work}
\label{s:rw}

Following the concerns raised in the introduction, we review the POI recommendation problem and the common algorithms used (\autoref{subsec:rw-problem}), the data sets with their preprocessing and biases (\autoref{subsec:rw-data}), and how travelers and locals have been distinguished and characterized (\autoref{subsec:rw-users}).

\subsection{POI Recommendation Problems}
\label{subsec:rw-problem}

Recommending venues to users when they visit a destination can involve several related recommendation problems. One of the most widely explored is the POI recommendation task, which aims to rank venues that might interest the user. However, other related recommendation problems incorporate additional sequential and spatial constraints. For example, in the next-POI recommendation task, the objective is to predict the specific place the user is going to visit next, based on their previous check-ins. In the itinerary recommendation scenario, the goal is to generate a sequence of meaningful POIs, considering factors such as geographical distance, venue schedules, and time and money budgets~\cite{DBLP:journals/csur/SanchezB22,DBLP:journals/jitt/WangHJ25,Herzog2019}.

These tasks are typically studied within a single metropolitan area: a model is trained and evaluated on the check-ins of one destination or separately on a few large ones~\cite{DBLP:journals/csur/SanchezB22}.
In doing so, studies tend to rely on the place labels that come with a data set or on a radius threshold.
Delineating a city rigorously is a research problem in its own right~\cite{Dong2024Defining}.
To compare destinations across data sets, we define them with a single region model in \autoref{subsec:destinations}.

Researchers have addressed these recommendation tasks using a wide range of algorithms. Earlier work mostly used similarity-based collaborative filtering and matrix factorization approaches, often extended to exploit geographical information~\cite{DBLP:journals/csur/SanchezB22}. Subsequent research has focused on neural networks, including graph-based neural networks~\cite{DBLP:conf/gis/HajisafiLSHSCS23}, and on hybrid/fusion approaches that combine different sources of information~\cite{DBLP:journals/tois/RahmaniABC22}; the emergence of large language models (LLMs) has also contributed to the development of new 
algorithms~\cite{DBLP:conf/recsys/WangHJ25}.

Despite advances in modeling techniques, the performance of POI recommendation approaches and the conclusions drawn from them ultimately depend on the characteristics of the data sets used for training and evaluation~\cite{Dietz2025Understanding}, which has even led to the use of simulated data when the available data is considered limited or of low quality~\cite{DBLP:journals/tsas/ZuflePWCKAKHD24}. Consequently, understanding where these data sets come from, which users they represent, and how they are processed is as important as understanding the recommendation algorithms themselves.

\subsection{Analysis of LBSN Data}
\label{subsec:rw-data}
To train and develop POI recommendation algorithms, most researchers make use of the check-ins available on LBSNs. 
Each check-in represents an interaction of a user with a physical location, normally a visit. Examples of the platforms used in the POI recommendation task include Foursquare, Gowalla, and Yelp. In general, these platforms provide, along with the user--venue interactions, additional information, including POI categories, timestamps of the visits, reviews, and, in some cases, contextual signals. 

The interactions between users and venues differ between platforms. For example, the available data sets based on Foursquare and Gowalla provide check-ins as implicit feedback, while the Yelp data set contains explicit feedback in the form of numerical ratings and reviews. Moreover, in most cases, users interact with the same POI more than once, which allows researchers to represent their preferences in different ways, such as frequency matrices, temporally ordered sequences of visits, or higher-order geometric objects like hexagons~\cite{DBLP:journals/datamine/SanchezBB23,DBLP:conf/gis/FarajiLAAYNP23}.

As the data available in LBSNs is very sparse, most researchers preprocess it, either by focusing on specific regions, cities, or countries, or by removing users and POIs with fewer interactions than a threshold~\cite{DBLP:conf/sigir/YuanCMSM13, DBLP:conf/kdd/LiuLLQX16}.
Repeating this removal until every remaining user and POI meets the threshold yields a $k$-core, typically with $k=5$ or $k=10$~\cite{DBLP:journals/tois/QinWJLZ24,DBLP:conf/sigir/Wang0WFC19}, although some studies apply the thresholds only once~\cite{DBLP:journals/tois/RahmaniABC22}.
Core filtering does not commute with a temporal split of the data~\cite{10.1145/3773078.3841280}, but how it affects different groups of users has, to our knowledge, not been studied.

Although LBSN data sets are widely used in POI recommendation, they may exhibit different biases and are not always an appropriate representation of real human mobility~\cite{DBLP:journals/tsas/ZuflePWCKAKHD24}. The characteristics of these data sets are largely determined by the platforms from which they originate. Reported check-ins are voluntary, so not all real visits are actually registered. Moreover, each LBSN may encourage certain user interactions~\cite{DBLP:conf/icwsm/WangSZZ16}, %
causing different distributions of the recorded check-ins, which introduces geographical, behavioral, and population biases~\cite{DBLP:journals/ncs/YabeLTLGM24}.
Hence, the interactions in these data sets do not necessarily represent the populations or behaviors that recommender systems are ultimately expected to support. In some cases, recommenders can inherit these biases and even amplify them, resulting in poor and unfair recommendations~\cite{Dietz2025Understanding,DBLP:journals/datamine/SanchezBB23}.

\subsection{Characterizing Travelers and Locals}
\label{subsec:rw-users}
Beyond the platform-specific biases discussed above, another important source of heterogeneity lies in the users represented in the data. LBSN data sets typically aggregate interactions from individuals with very different relationships to a destination, ranging from long-term residents to first-time visitors. In POI recommendation, this distinction is particularly relevant because these groups often pursue different goals, exhibit different mobility patterns, and interact with destinations in different ways. Consequently, understanding whether interactions originate from locals or travelers becomes a prerequisite for interpreting the behavior captured by a data set and for assessing the suitability of that data for recommendation tasks.

However, there is no established standard for distinguishing between travelers and locals in data sets, which means that researchers rely on heuristics to make this distinction~\cite{Kariryaa2018}. Some studies set a maximum of 21 days between the first and last check-in of a user in a city for that user to be considered a tourist~\cite{DBLP:conf/ht/ChoudhuryFAGLY10,DBLP:journals/ipm/SanchezB21}. 
Other studies used similar values: \citet{Girardin01032008} and \citet{MANCA201756} used 30 and 20 days, respectively. In other studies, users were considered residents of a particular city if they had recorded check-ins there and had explicitly indicated it as their city or country of residence~\cite{Vu03042021}.

Another issue altogether is the distinction between different types of travelers and locals, since each group is heterogeneous. \citet{DBLP:conf/um/SanchezD22} used clustering to show that locals can be divided mainly by how much they have explored their city. They obtained three types of locals, distinguished largely by the POIs visited and the days spent in the city. Travelers, in turn, were categorized by how, how much, and how far they traveled, resulting in four types defined 
primarily %
by the domestic trips taken and the cities visited.

This distinction between user profiles is important because studies have shown that travelers and locals exhibit different behaviors in cities. Researchers have found that locals tend to follow more structured daily and weekly routines, while travelers tend to have less distinct patterns of activity throughout the week~\cite{Vu03042021, ica-proc-4-26-2021}. Researchers have also found that travelers tend to make smaller intra-urban displacements and have a smaller radius of gyration~\cite{DBLP:journals/comcom/FerreiraSL20} and tend to be more spatially concentrated in urban destinations, while residents generally interact with places spread over broader geographic areas~\cite{DBLP:journals/ijgi/BarrenaHerranMG25a}. However, some studies also report that both groups show comparable behavior in certain leisure activities, such as shopping and dining~\cite{Vu03042021, DBLP:journals/comcom/FerreiraSL20}.

\section{Data and Methods}
\label{s:Datasets}
\label{sec:methods}

In this section, we first describe the six data sets that we analyze (\autoref{subsec:datasets}).
Any distinction between travelers and locals rests on two decisions: what counts as a \emph{place} a user can be local to, and which observable signal in the interaction stream separates locals from travelers.
We therefore define these places as destinations through a region model of metropolitan areas (\autoref{subsec:destinations}) and describe the method to divide users into travelers and locals (\autoref{subsec:determining}). Next, we introduce the data characteristics (\autoref{subsec:characteristics}) and the $k$-core preprocessing (\autoref{subsec:kcore-setup}) through which we compare the two 
groups of users. %
An interactive dashboard accompanying this paper allows exploration of the data sets (\autoref{subsec:dashboard}).

\subsection{Data Sets}
\label{subsec:datasets}

Although some of the six data sets are more than a decade old, they are still widely used in offline experimentation for POI recommendation approaches, especially Foursquare and Gowalla~\cite{DBLP:journals/csur/SanchezB22,DBLP:journals/jitt/WangHJ25}.
They come from three kinds of platforms: the photo-sharing site Flickr, three LBSNs built around check-ins, and two review platforms. \autoref{tab:datasets} gives an overview of the data sets.

\begin{table}[t]
\caption{\textbf{The six data sets come from platforms with different purposes, periods, and geographic scope.}}
\label{tab:datasets}
\footnotesize
\setlength{\tabcolsep}{3pt}
\input{tables/dataset_overview}
\end{table}

\begin{description}
\item[YFCC100M\footnotemark] The Yahoo Flickr Creative Commons 100 Million data set was created in 2014 as part of the Yahoo Webscope program and was, at its release, the largest public multimedia collection~\cite{DBLP:journals/cacm/ThomeeSFENPBL16}.
It holds 100M media objects, $\sim$99.2M photos and 0.8M videos, uploaded to Flickr from the platform's launch in 2004 until early 2014 and published under a Creative Commons license; 48M of the photos carry a geographic coordinate. %
Unlike the other data sets, YFCC100M records where people took photographs rather than which venues they visited, so we derived its POIs by rounding the coordinates of the photos to three decimal places, i.e., to cells of about 110\,m.%
\footnotetext{YFCC100M: \url{https://multimediacommons.wordpress.com/yfcc100m-core-dataset}}

\item[Gowalla\footnotemark] 6.4M public check-ins by 107k users from February 2009 to October 2010, collected by \citet{DBLP:conf/kdd/ChoML11} together with the platform's friendship network, which was obtained through its public API.
Gowalla paired check-ins at user-created ``Spots'' with game elements: each check-in stamped a digital passport, and users could pick up and leave virtual items at venues~\cite{MacworldGowalla2010}.
As the platform was wound down at the end of January 2012, the data set is a closed record of a platform that no longer exists.%
\footnotetext{Gowalla: \url{https://snap.stanford.edu/data/loc-Gowalla.html}}

\item[Brightkite\footnotemark] 4.5M public check-ins by 51k users from April 2008 to October 2010, released alongside Gowalla with the platform's friendship network~\cite{DBLP:conf/kdd/ChoML11}.
Brightkite was one of the first LBSNs: it let users check in at their current location, attach notes and photos, and connect with nearby friends, and it dropped its invite-only status and opened to the public in December 2008~\cite{WiredBrightkite2008}.
Like Gowalla, the platform has since been discontinued, so its data cannot be updated or extended.%
\footnotetext{Brightkite: \url{https://snap.stanford.edu/data/loc-Brightkite.html}}

\item[Foursquare\footnotemark] 33M check-ins from April 2012 to September 2013 by 267k users at 3.7M venues, collected by \citet{DBLP:journals/tist/YangZQ16} as a global-scale data set covering 415 cities in 77 countries.
Foursquare launched in 2009 and opened its Places API to developers in the same year~\cite{FoursquareHistory}.
It was built around venue check-ins, badges, mayorships, and tips~\cite{DBLP:conf/chi/LindqvistCWHZ11}, and in 2011 added recommendations and search~\cite{Jeffries2011Foursquare}.
The same authors released further Foursquare data sets, among them check-ins in New York City and Tokyo, and \citet{DBLP:journals/csur/SanchezB22} list many other data sets derived from the platform that are widely used in the POI recommendation domain.%
\footnotetext{Foursquare: \url{https://sites.google.com/site/yangdingqi/home/foursquare-dataset}}

\item[Yelp\footnotemark] 7.9M reviews and tips by 2M users, written between February 2005 and January 2022 on Yelp, where users find and rate local businesses based on their details, photos, ratings, and reviews.
It is the only data set published by the platform itself, as a subset of its data intended for educational use.
It originated in the Yelp Dataset Challenge and has been extended in regular releases since. The current version covers 150k businesses in 11 metropolitan areas, but leaves out the largest US cities.
The data set is thus a sample selected by the platform, and the reviews record explicit ratings rather than visits.%
\footnotetext{Yelp: \url{https://business.yelp.com/data/resources/open-dataset/}}

\item[Google Local\footnotemark] 662M Google Maps reviews by 114M users of 5M businesses, written up to September 2021, with ratings, images, categories, and coordinates~\cite{DBLP:conf/acl/LiSM22,DBLP:conf/sigir/0003HLZM23}.
Despite its enormous size, the current version covers only US destinations and is distributed per state.
As in Yelp, the median user in the data wrote a single review, so the data set describes the businesses far better than the users. Although this data set has been used for tourism planning and selecting POIs~\cite{DBLP:conf/acl/ShaoW0025,10.1145/3811405,10.1145/3841477}, it is not as widely used as others, such as Foursquare or Gowalla~\cite{DBLP:journals/csur/SanchezB22}.  %
\footnotetext{Google Local: \url{https://mcauleylab.ucsd.edu/public_datasets/gdrive/googlelocal}}
\end{description}

\subsection{Destination Model}
\label{subsec:destinations}

Some data sets contain a place label, but each defines it differently, so instead we built our own region model.
We aggregated check-ins to metropolitan areas derived from the GeoNames gazetteer~\cite{geonames_cities15000}, which lists 34,000 populated places with more than 15,000 inhabitants.
Administrative boundaries are a poor basis for delineating destinations as they often split a metropolis into many units.
We therefore built a universal region model in two steps: we merged the places into metropolitan areas and then assigned every check-in to one of them.

For the first step, we agglomerated all places greedily by decreasing population: the most populous place not yet assigned became the \emph{anchor} of a new metropolitan area and absorbed every unassigned place within 25\,km great-circle distance.
This step was repeated until every place belonged to a metropolitan area.
A place is absorbed only if it lies within 25\,km of the anchor itself, so an area cannot grow by chaining through intermediate towns.
Polycentric conurbations therefore remain several destinations rather than one: Dallas and Fort Worth stay apart, as do Essen, Dortmund, and D\"usseldorf in western Germany.
In the second step, each check-in was matched to the nearest place and attributed to that place's anchor.
A metropolitan area is thus the union of the 
influence zones
of its member places: its extent follows the settlement pattern rather than a fixed circle, and every check-in belongs to exactly one area.

The model yields 14,418 metropolitan areas around the world.
Most are simple: 63\% consist of a single place, and 90\% of at most four.
Only the large conurbations merge many places, e.g., 199 around Paris, 102 around London, and 49 around New York City, whose metropolitan area comprises the five boroughs and nearby cities such as Newark and Jersey City.
The model is deterministic, has a single distance parameter, which we tuned to 25\,km, and is identical for all data sets, which makes destinations comparable across them.
We refer to these metropolitan areas as \emph{destinations} throughout the paper.
This region model defines the unit of analysis for everything that follows: localness, destination coverage, and the per-destination statistics.
The dashboard's \href{https://linusdietz.com/research/travelers-locals/cities_map.html}{metro-area map} shows all metropolitan areas of the region model.

\autoref{tab:regions} summarizes how the region model partitions each data set.
The merging matters in every one of them: the check-ins fall on two to seven times as many GeoNames places as there are destinations, so without it, a metropolis would be split into several regions, and its residents would appear as travelers in most of them.
However, destinations are compact.
The median check-in lies between 6 and 11\,km from the center of its destination, and between 83\% and 99.6\% of the check-ins lie within the 25\,km merge radius. The remainder are check-ins in rural areas, which are assigned to the nearest destination.

\begin{table}[t]
\caption{\textbf{The region model merges the places of each data set into compact destinations, which the platforms cover unevenly.}
\emph{Places} is the number of GeoNames places on which the check-ins of a data set fall, and \emph{Destinations} the number of metropolitan areas into which the region model merges them, in total and by continent.
\emph{Median check-ins} is the median number of check-ins per destination.
The distance to the center is measured from each check-in to the anchor of its destination.}
\label{tab:regions}
\footnotesize
\setlength{\tabcolsep}{3pt}
\input{tables/region_model}
\end{table}

\subsection{Determining Travelers and Locals}
\label{subsec:determining}
\citet{Kariryaa2018} formalized localness and evaluated heuristics for check-in-based data: \emph{Plurality} and \emph{GeometricMedian} derive a single home region from the bulk of a user's interactions, and \emph{nDays}
labels a user a local of every region in which their period of interaction spans more than $n$ days.
All these heuristics are error-prone, so \citet{Dietz2020} proposed pairing them with data-quality criteria. For this work, we chose the \emph{nDays} heuristic, as it works on very sparse interaction data and does not need additional quality criteria.
It also allows a person to be a local of several regions, which is realistic, as repeated visits can indicate familiarity with a destination.

We adopted the \emph{nDays} heuristic on top of the region model: a user is a \emph{local} of a metropolitan area if their check-ins there span at least 30 days between the first and the last, and a \emph{traveler} otherwise.
The 30-day threshold is deliberately conservative and matches the threshold used in Williams' study of travelers and locals on iNaturalist~\cite{Williams2023iNaturalist}. Lower thresholds, e.g., $n=10$, have been reported to be unreliable~\cite{Kariryaa2018}.
We accept that repeated visits over a longer period make a person count as a local, even when each trip is short.
In contrast, residents who interact only rarely or within a short period are labeled travelers.
Throughout the paper, \emph{travelers} and \emph{locals} therefore denote the 
groups %
assigned by this heuristic, rather than a verified place of residence.

\subsection{Data Characteristics}
\label{subsec:characteristics}

To capture the differences between travelers and locals from a recommender system evaluation perspective, we compared the interaction matrices (users $\times$ items) a recommender would be trained on~\cite{Dietz2025Understanding}.
To allow a comparison between touristic destinations and destinations with less tourism, we ranked each data set's destinations with at least 1,000 check-ins by their share of traveler check-ins and split them into terciles: \emph{touristic}, \emph{mixed}, and \emph{residential}.
Since the ranking uses the share of travelers within each data set, the terciles reflect how touristic a destination is according to that platform.
We then computed three relevant data characteristics, namely density, popularity bias, and the radius of gyration~\cite{DBLP:conf/um/SanchezD22}, separately for the locals and for the travelers of each destination, and compared their distributions across the destinations of each tercile.

\emph{Density} (Equation~\ref{eq:density}) measures how much information the user $\times$ item check-in matrix holds. A denser matrix gives collaborative filtering methods more information to work with.
\emph{Popularity bias} (Equation~\ref{eq:pop_bias}) follows \citet{DBLP:conf/flairs/AbdollahpouriBM19}: the mean popularity of the items that a user checked in to, where the popularity of an item is quantified as the number of users who visited it.
The \emph{radius of gyration} (Equation~\ref{eq:radius}) captures the geographic extent of the mobility of a user with respect to their center of activity~\cite{Dietz2025Understanding}.

\begin{equation}
   \text{Density} = \frac{|C|}{|U| \times |I|},
   \label{eq:density}
\end{equation}
where $U$ and $I$ denote the sets of users and items (venues), and $C$ the set of their interactions, i.e., of distinct user--item pairs with at least one check-in.

\begin{equation}
\text{Popularity bias}_u = \frac{\sum_{i \in I_u} \phi(i)}{|I_u|},
\label{eq:pop_bias}
\end{equation}
where $I_u$ is the set of items that user $u$ checked in to and $\phi(i)$ the number of users who visited item $i$.

\begin{equation}
	\text{Radius of gyration}_u = \sqrt{\frac{\sum_{i \in I_u} \mathit{distance}\big((lat_i, lon_i), c_u\big)^2}{|I_u|}},
    \label{eq:radius}
\end{equation}
where $c_u$ is the centroid of the items in $I_u$, $\mathit{distance}$ the great-circle distance, and $lat_i$ and $lon_i$ the corresponding geographic coordinates of item $i$.

For the popularity bias and the radius of gyration, we report the mean over the users of each group in a destination.

\subsection{Data Set Preprocessing}
\label{subsec:kcore-setup}

POI recommenders are rarely trained on a data set as released.
The standard first preprocessing step is a \emph{$k$-core} filter, which repeatedly removes all users and all POIs with fewer than $k$ interactions until every remaining user and POI has at least $k$ interactions.
Common choices are $k=5$~\cite{DBLP:journals/tois/QinWJLZ24,DBLP:conf/um/WuSWZZO26} and $k=10$~\cite{DBLP:conf/sigir/Wang0WFC19,DBLP:conf/www/XuCZC24,DBLP:conf/recsys/WangHJ25}, although some studies apply the two thresholds only once instead of recursively~\cite{DBLP:journals/tois/RahmaniABC22}.
The filter is meant to remove users and POIs with too few interactions---also called \textit{cold} users or items---for a collaborative model to learn from.
However, as \autoref{subsec:char-results} shows, sparse interactions are exactly what characterizes travelers.
We therefore measured how much of each data set a $k$-core removes, and from which user group, %
for 
$k \in \{2$, $5$, $10\}$. %

We distinguished the two settings in which the filter is applied.
In the \emph{global} setting, one model is trained on the whole data set, and the core is computed over all its users and POIs, so that a user's interactions in any destination count toward $k$.
In the \emph{per-destination} setting, a model is trained and evaluated on a single destination, as is common in POI recommendation~\cite{DBLP:journals/csur/SanchezB22}, and the core is computed within that destination alone, so that a user needs $k$ interactions there.
We counted an interaction as a distinct user--POI pair, i.e., an entry of the binary interaction matrix. Hence, repeated check-ins of a user at the same POI do not count toward $k$, but are removed together with the pair.
The labels are those of \autoref{subsec:determining}, assigned to the unfiltered data.
Since a user can be a local of one destination and a traveler in another, we counted users per destination when comparing the two 
groups.

\subsection{Interactive Dashboard}
\label{subsec:dashboard}

To allow readers to explore the six data sets beyond the figures in this paper, we provide an interactive dashboard at \url{https://linusdietz.com/research/travelers-locals/}, which builds on the same pipeline as our analysis.
Each of its five views extends one or more of the results in \autoref{sec:results} from the aggregates we report to individual data sets and destinations:

\begin{description}
\item[\href{https://linusdietz.com/research/travelers-locals/}{Overview}] compares the data sets by size, user base, temporal coverage, and geographic extent.
We split the check-ins of each data set into those made by locals and those made by travelers, following the classification in \autoref{subsec:determining}.
An activity timeline spans the period from the first to the last check-in of each data set, and a summary table lists the general statistics side by side for direct comparison.
Together with the metro-area map of \autoref{subsec:destinations}, this view provides the context for the global coverage shown in \autoref{fig:checkins-boxes}.

\item[\href{https://linusdietz.com/research/travelers-locals/}{Data Characteristics}] treats each data set as a recommender system would: as a user--item matrix whose items are venues~\cite{Dietz2025Understanding}, i.e., the matrix described in \autoref{subsec:characteristics}.
It reports the size, sparsity, and skew of this matrix through its density, its shape (the ratio of users to items), and the number of interactions per user and per item.
Gini coefficients for users and items, the median popularity bias, and the mean long-tail share describe how unevenly the interactions concentrate on a few active users and popular venues.
The measures that we do not define in this paper follow the definitions of \citet{Dietz2025Understanding}.
Later, \autoref{fig:tercile-characteristics} compares density and popularity bias between travelers and locals and across destination types, whereas this view reports these and further measures for each data set as a whole.

\item[\href{https://linusdietz.com/research/travelers-locals/}{Mobility Characteristics}] describes how the users of each data set move.
It reports three measures: first, the distance of a user's venues from the city center, which corresponds to the distance to the anchor of a destination in \autoref{tab:regions}; second, the radius of gyration (\autoref{subsec:characteristics}), which captures how spatially spread a user's activity is around its center~\cite{Dietz2025Understanding}; and third, the active duration, i.e., the number of days between a user's first and last check-in, the quantity on which the \emph{nDays} heuristic of \autoref{subsec:determining} is based.
Each measure is first computed per user and then averaged across the data set.
A table complements the charts with the mean, median, standard deviation, skewness, and kurtosis of each measure, so that skewed distributions, in which a few extreme users dominate the average, can be recognized at a glance.
These distributions put into context the gap in the radius of gyration between locals and travelers that 
we discuss
in \autoref{subsec:char-results}.

\item[\href{https://linusdietz.com/research/travelers-locals/}{Cities}] breaks the local and traveler check-ins down by destination for a selected data set.
A bar chart shows the destinations with the most check-ins, split into local and traveler activity, and a second chart shows the local share of every destination with at least 50 users: the smaller a destination's local share, the more touristic it appears in the data.
This is the per-destination breakdown behind the distributions in \autoref{fig:locality}, and the ranking from which we derived the touristic, mixed, and residential terciles (\autoref{subsec:characteristics}), albeit with a lower size threshold than the 1,000 check-ins we required there.
A summary lists the most touristic and the most local destinations of the data set, and a search field reports the split for any destination, so that readers can compare it with the official visitor numbers we used in \autoref{subsec:tourism-stats}.

\item[\href{https://linusdietz.com/research/travelers-locals/}{Locals \& Travelers Map}] plots every check-in of a selected data set as a dot on an interactive map, colored by whether the user who made it is a local or a traveler.
Zooming in reveals individual streets and venues, so readers can inspect any destination in the same way as we did for New York City in \autoref{fig:nyc-maps}, including the differences between venue-based and coordinate-based platforms discussed in \autoref{subsec:within-city}.
The visualization is inspired by Fischer's \emph{Locals and Tourists} maps~\cite{Fischer2010LocalsTourists}, which color geotagged Flickr photos by whether the photographer is a local or a visitor.\footnote{\url{https://www.flickr.com/photos/walkingsf/albums/72157624209158632/}}
\end{description}

\section{Results}
\label{sec:results}

In this section, we first examine the global coverage of the data sets (\autoref{subsec:coverage}) and then analyze the implications of separating travelers and locals: across data sets, within a destination, and over the year (\autoref{subsec:within-city}), and through the data characteristics of the resulting subsets (\autoref{subsec:char-results}). Next, we examine how the common $k$-core preprocessing changes the balance between the two groups (\autoref{subsec:preprocessing}). Finally, we validate the resulting traveler shares against official tourism statistics (\autoref{subsec:tourism-stats}).

\subsection{Global Coverage}
\label{subsec:coverage}

\begin{figure}[tbp]
	\centering
	\includegraphics[width=\textwidth,height=0.88\textheight,keepaspectratio]{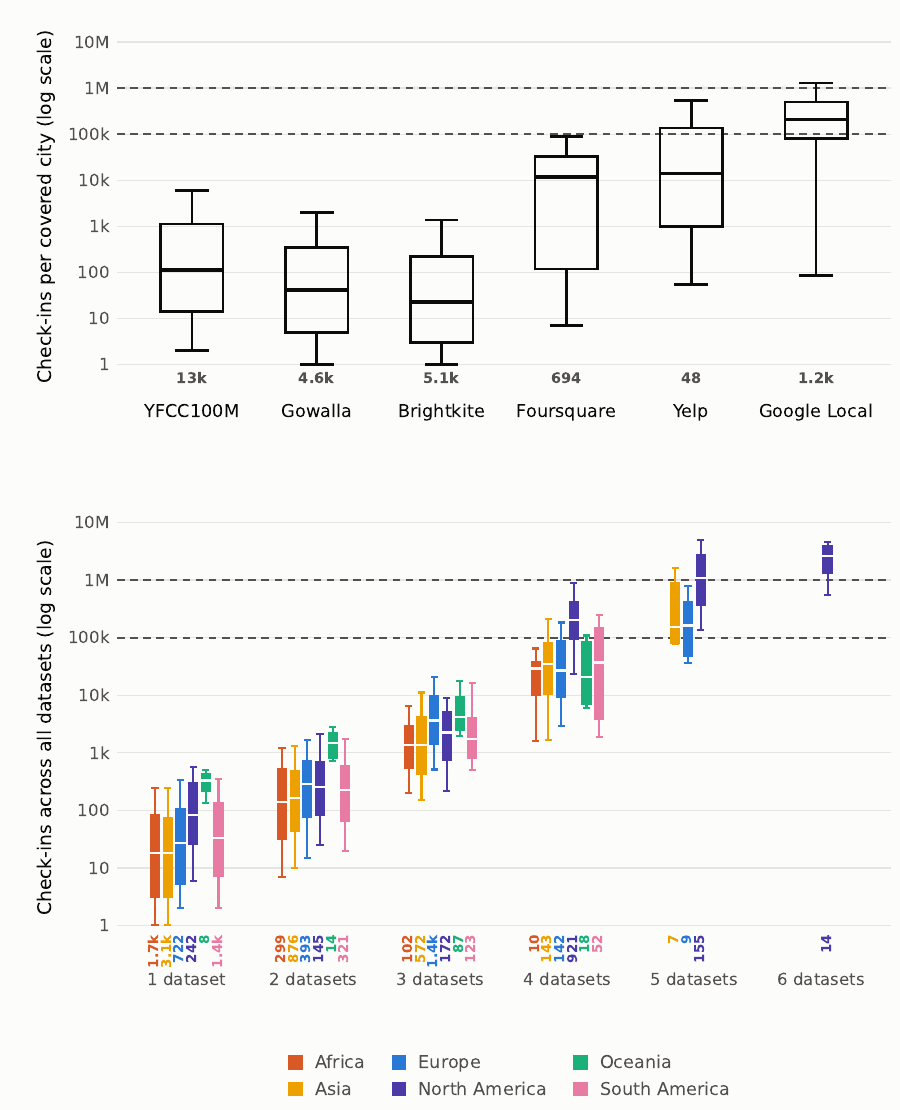}
	\caption{\textbf{Size and coverage of the data sets are unequally distributed.} Check-ins per covered destination for each data set (top), and check-ins per destination summed across all data sets, grouped by the number of data sets that cover the destination and by continent (bottom). The colored number below each box gives the number of destinations it summarizes. Box whiskers span the 10th to 90th percentile.}
	\label{fig:checkins-boxes}
\end{figure}

\autoref{fig:checkins-boxes} groups check-ins by destination, i.e., by the metropolitan areas defined in \autoref{subsec:destinations}, and shows that check-in volume increases by about four orders of magnitude from the destinations present in one data set to those present in all six.
Volume matters for recommender systems research.
We marked the 100k and 1M interaction thresholds with dashed lines, as they signify two milestones in the sizes of recommender systems data sets:
the MovieLens 100k edition was the first major recommendation data set~\cite{Harper2015}, and the 1M edition is currently the most widely used data set in academic research and the accepted minimum size for training and evaluating modern recommendation models~\cite{Bauer2024}.
Only a few destinations pass the 1M bar, and these are the ones most used in POI recommendation~\cite{DBLP:journals/csur/SanchezB22}.

The platforms also differ in which parts of the world they cover (\autoref{tab:regions}).
Yelp and Google Local are limited to North America. The few destinations Google Local has elsewhere hold a handful of reviews each.
YFCC100M, Gowalla, and Brightkite reach thousands of destinations on all continents, but most of them are thinly covered: the median destination in Africa, Asia, and South America has fewer than 70 check-ins in YFCC100M and fewer than ten in the other two.
Foursquare is the only data set whose destinations are covered evenly, with a median of several thousand check-ins on every continent.

Taken across data sets, the geographic coverage is lopsided as well.
Destinations that appear in a single data set are mostly in Africa, Asia, and South America, while North America has 155 destinations included in five data sets and 14 covered by all six.
No destination in Africa, Oceania, or South America is included in more than four data sets, and where a destination is covered by only three, even the combined check-ins are too few to train a modern recommender.
The WEIRD (Western, Educated, Industrialized, Rich, and Democratic) bias~\cite{Linxen2021} is thus prevalent in these data sets.

Hence, with respect to \ref{rq:coverage}, we found that, globally, many destinations are covered, but most of them have too few interactions for independent model training. %
Furthermore, since the large data sets come from Western platforms, other regions and user profiles from other cultures are underrepresented.

\subsection{Travelers' and Locals' Check-in Behavior}
\label{subsec:within-city}

\begin{figure}[tbp]
	\centering
	\includegraphics[width=\textwidth]{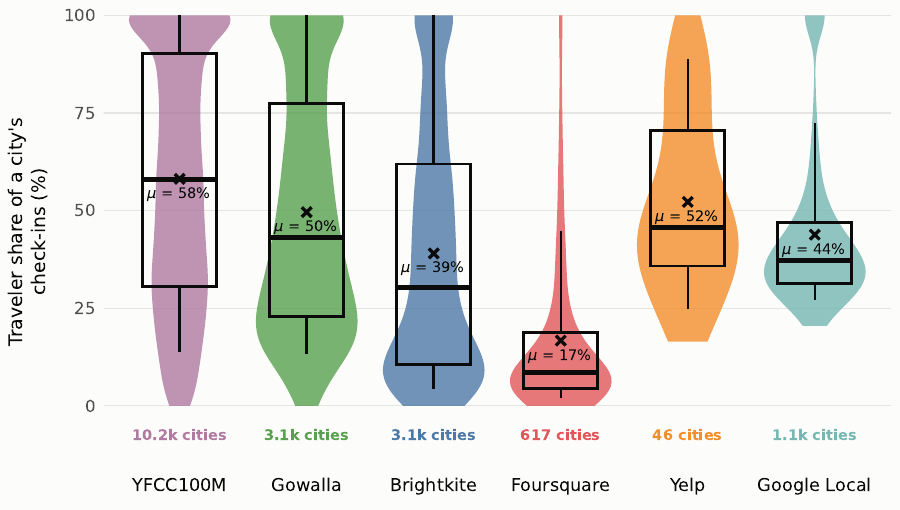}
	\caption{\textbf{The share of traveler check-ins over the covered destinations varies substantially by data set.} The whiskers of the box plots span the 10th to 90th percentile.}
	\label{fig:locality}
\end{figure}

Across destinations, the balance between locals and travelers depends mostly on the platform and, to a lesser degree, on the place. \autoref{fig:locality} shows the share of traveler check-ins per data set and destination: Foursquare has the largest share of local check-ins, while the Flickr images in YFCC100M are mostly taken while traveling.

\begin{figure}[p]
\centering
\begin{subfigure}[t]{0.48\textwidth}
  \centering\includegraphics[width=\linewidth,height=0.39\textheight,keepaspectratio]{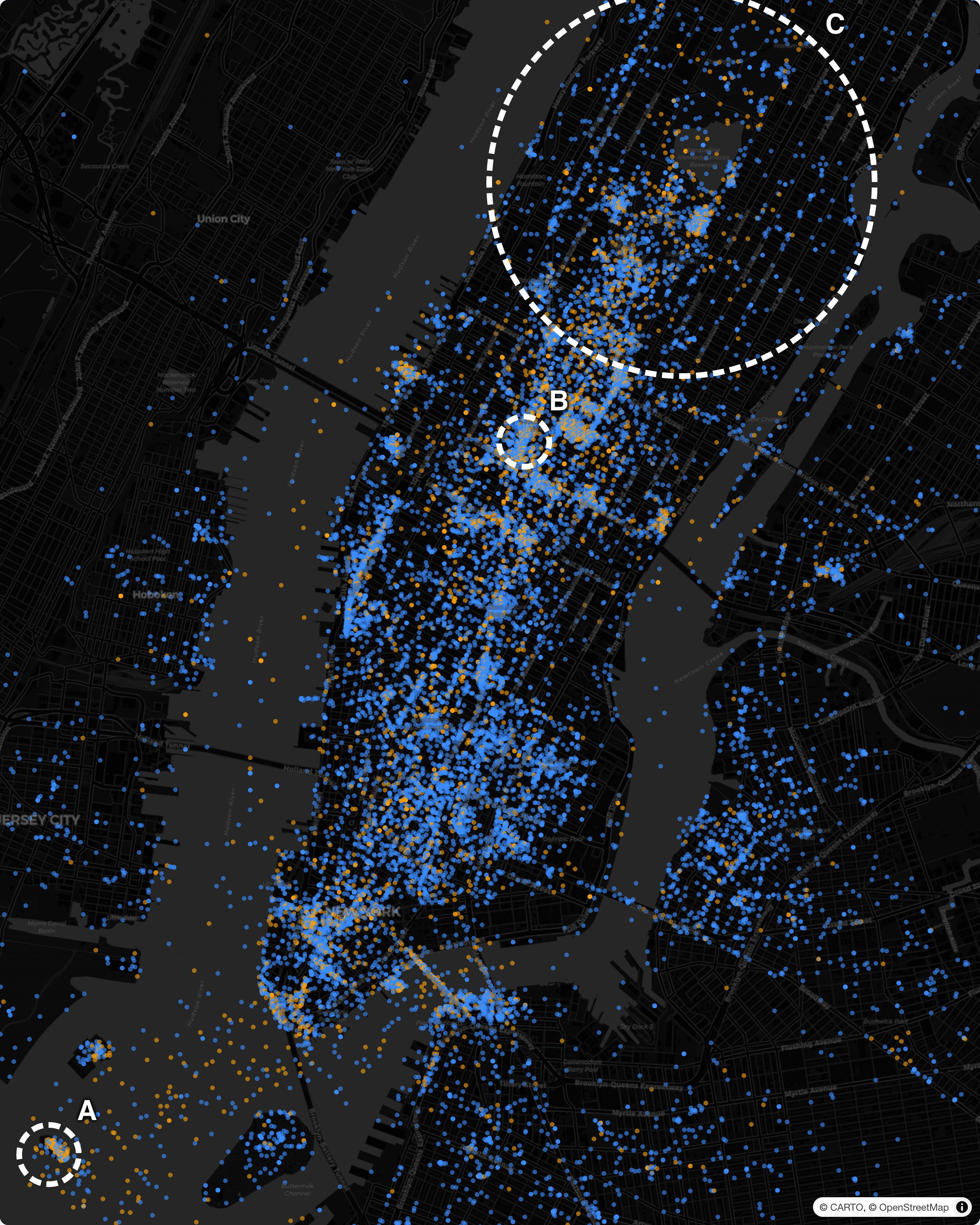}
  \caption{YFCC100M -- Geolocated images}
  \label{fig:nyc-yfcc}
\end{subfigure}\hfill
\begin{subfigure}[t]{0.48\textwidth}
  \centering\includegraphics[width=\linewidth,height=0.39\textheight,keepaspectratio]{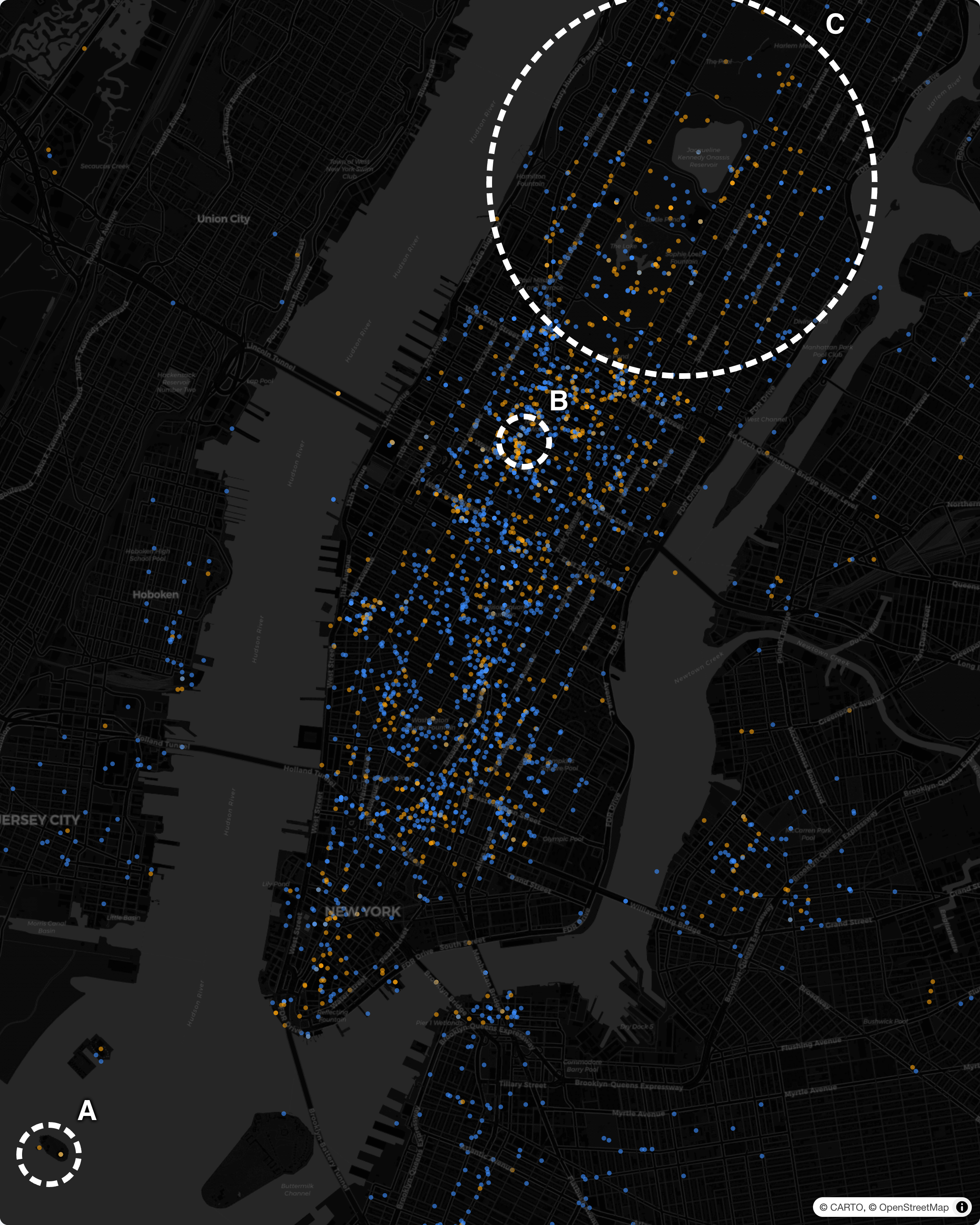}
  \caption{Gowalla -- ``Spot'' check-ins}
  \label{fig:nyc-gowalla}
\end{subfigure}

\begin{subfigure}[t]{0.48\textwidth}
  \centering\includegraphics[width=\linewidth,height=0.39\textheight,keepaspectratio]{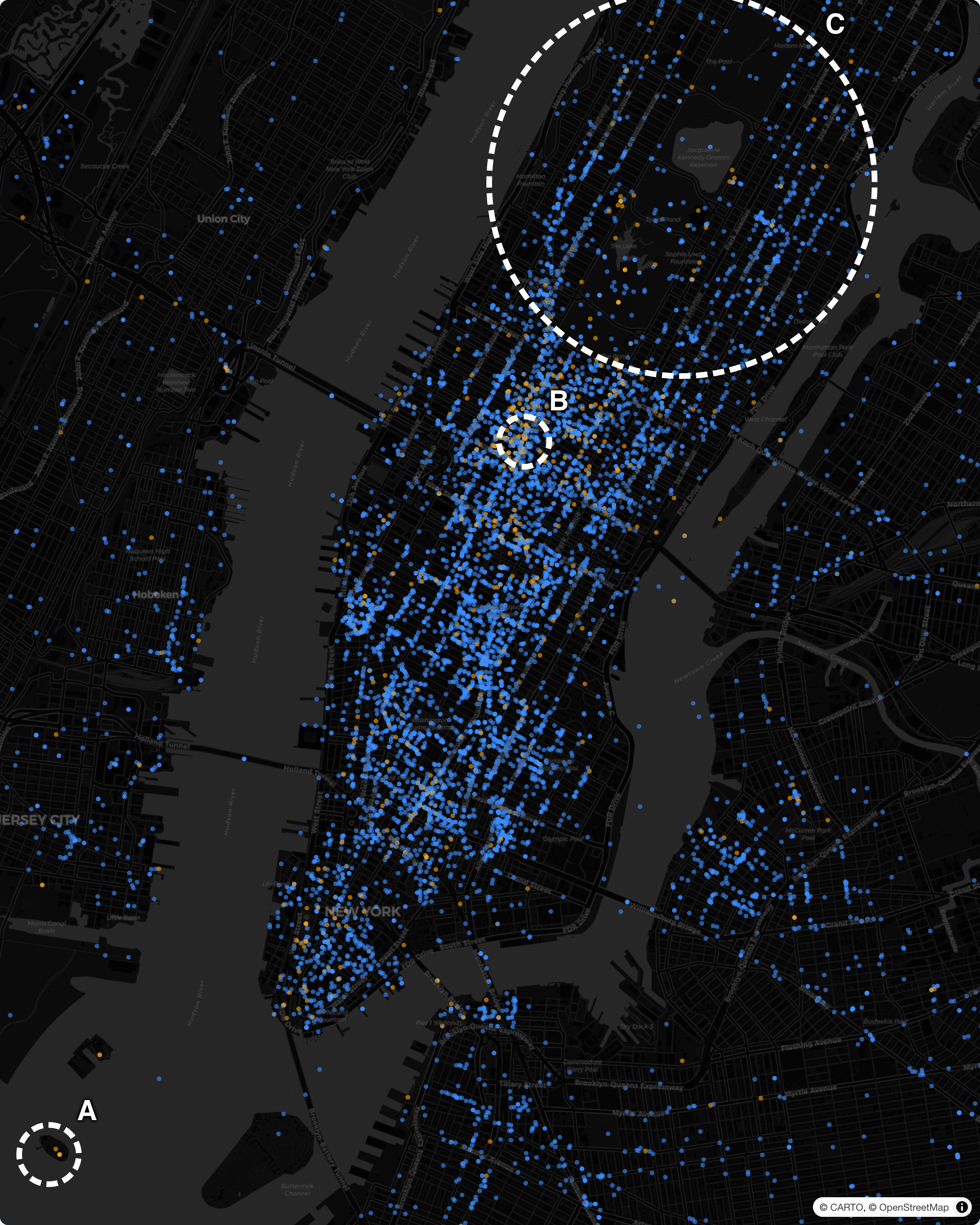}
  \caption{Foursquare -- Venue check-ins}
  \label{fig:nyc-foursquare}
\end{subfigure}\hfill
\begin{subfigure}[t]{0.48\textwidth}
  \centering\includegraphics[width=\linewidth,height=0.39\textheight,keepaspectratio]{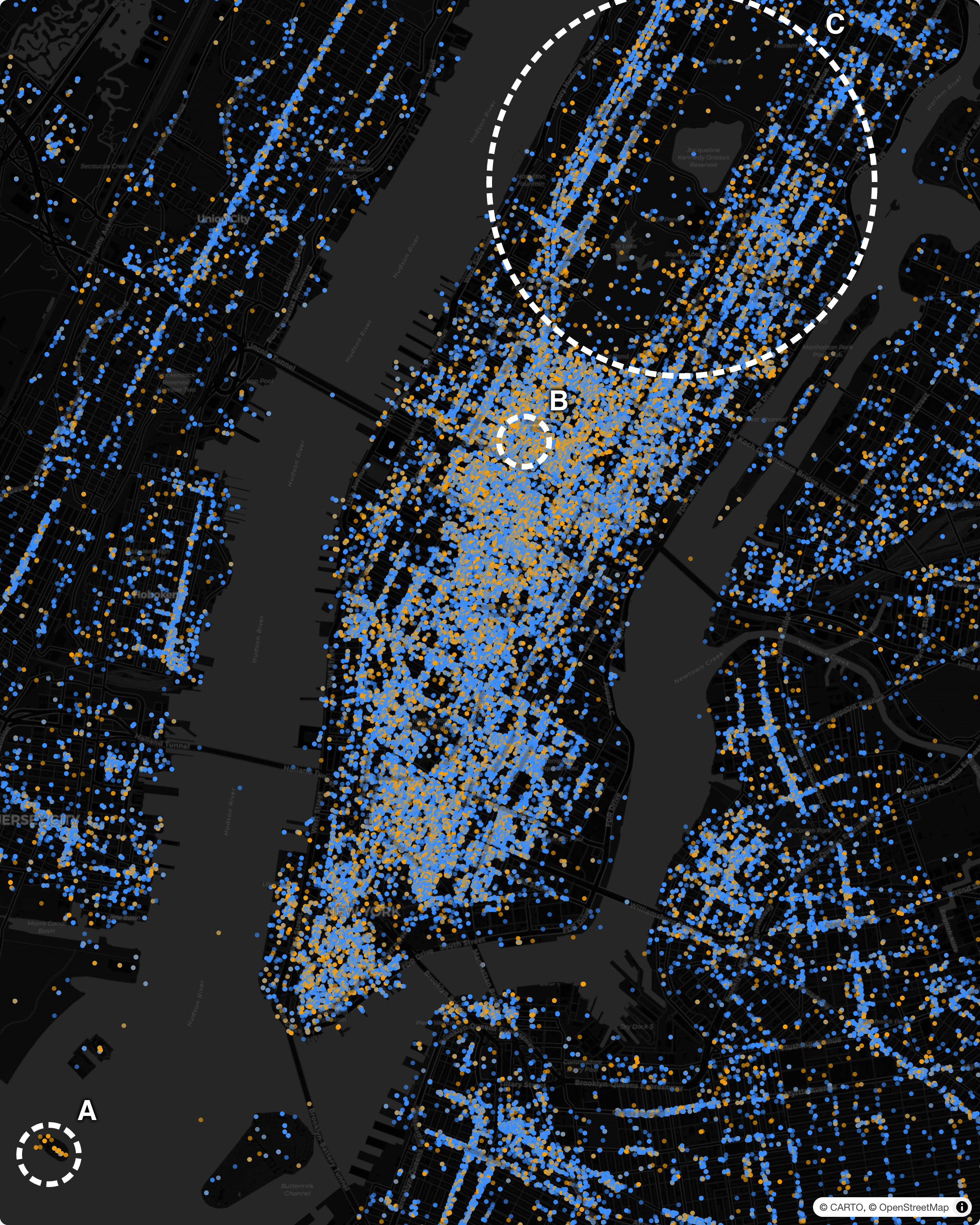}
  \caption{Google Local -- Venue reviews}
  \label{fig:nyc-google-local}
\end{subfigure}
\caption{\textbf{Urban visitation patterns vary substantially by data set.} Part of New York City, USA, seen through four data sets: check-ins colored by whether the user is classified as a local (blue) or a traveler (orange).
We highlight three specific areas: \emph{(A) Liberty Island}, an attraction with no resident population, \emph{(B) Times Square}, a tourist attraction amid Midtown's dense local activity, and \emph{(C) Central Park}, where both populations mix.
The venue-based Google Local and Foursquare data sets cover venues in Manhattan densely but have a significant gap in Central Park, whereas Gowalla and YFCC100M, which do not rely on formal POIs, cover it almost as densely as the surrounding streets.
}
\label{fig:nyc-maps}
\end{figure}

Within a single destination, the data sets disagree both on where the activity happens and on who generates it.
\autoref{fig:nyc-maps} shows the spatial patterns of check-ins in New York City, USA, from different data sets.
The check-in-based Foursquare data set and the review-based Google Local data set are concentrated at venues along streets, while images from Flickr are scattered everywhere, including over the rivers and parks. This is because, unlike check-in platforms such as Foursquare or Gowalla, where the coordinates are associated with specific venues, the geographical information on Flickr is stored in the photographs' metadata, and in some cases users can even assign the coordinates manually~\cite{DBLP:conf/sigir/Hauff13}. Hence, to generate user--POI interactions, additional processing is needed. 
Crucially, the sheer volume of check-ins varies drastically, which has implications for the types of recommendation models that can be trained.
Furthermore, the uneven distribution of visits to different places, such as attractions, cafes, or parks, influences what kinds of places can be recommended~\cite{Dietz_2024}.

\begin{figure}[tbp]
	\centering
	\includegraphics[width=\textwidth]{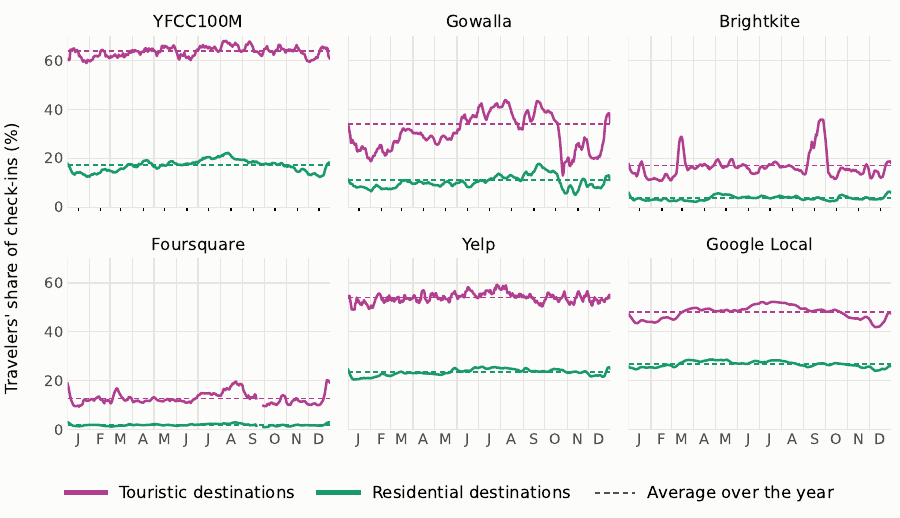}
	\caption{\textbf{The traveler share depends on the type of destination far more than on the season.}
		Share of the check-ins made by travelers per day of the year, in the touristic and in the residential destinations of each data set (\autoref{subsec:characteristics}).
		The check-ins of each day of the year are summed over all years and smoothed with a 7-day moving average; the dashed lines give the share over the whole year.}
	\label{fig:seasonality}
\end{figure}

The balance between the two groups does not follow the seasons either.
\autoref{fig:seasonality} shows the share of traveler check-ins through the year, separately for the touristic and residential destinations of each data set, i.e., the top and bottom terciles of \autoref{subsec:characteristics}.
For every day of the year, we summed the check-ins of all years by their local date and smoothed both groups with a 7-day moving average. This was done to remove weekly effects.
For this plot, we left out the users whose first check-in falls within the last 30 days of a data set, as they would, by definition, be classified as travelers.
In YFCC100M, Yelp, and Google Local, whose check-ins span seven or more years, the share is higher in summer than in winter, as vacation travel would suggest.
Yet it differs by only 3 to 8 percentage points between the lowest and the highest month, whereas the two destination types are 21 to 47 points apart.
How touristic a destination appears on a platform is thus a stable property, with surprisingly little seasonal influence.

The remaining departures from the flat pattern stem from data collection.
The Gowalla curve is in effect a single year, from November 2009 to October 2010, over which the traveler share of the touristic destinations rose from below 30\% to almost 40\% as the platform grew; the drop in late October is where the end of this year meets its beginning.
The interruption in Foursquare in late September is a period for which the data set does not contain check-ins, likely because data collection was paused.
Of the two peaks in Brightkite, the one in March is a real event, the South by Southwest festival in Austin, which accounts for 39\% of the traveler check-ins in touristic destinations in March 2009.
The larger one in September is due to 13 accounts, each checking in about 2,100 times at a single venue in the fall of 2010, and 12 of them did so within less than 30 days, which makes them travelers.

Behind the gap between the two destination types are fundamentally different ratios between the check-in volumes of the two groups.
In residential destinations, there are 52 local check-ins for every traveler check-in in Foursquare, 26 in Brightkite, 8 in Gowalla, 5 in YFCC100M, and 3 in Yelp and Google Local.
In touristic destinations, locals still generate most of the check-ins in Foursquare (6.9 per traveler check-in), Brightkite (4.8), and Gowalla (1.9). The two groups are roughly even in Google Local (1.1), and travelers hold the majority only in Yelp (54\%) and YFCC100M (64\%).
Moreover, the residential destinations are the large ones.
They hold 61\% to 67\% of all check-ins in Foursquare, YFCC100M, Yelp, and Google Local, whereas the touristic destinations hold between 1\% (Yelp) and 19\% (Brightkite) of a data set.
In each of the ten largest destinations of Foursquare, among them Istanbul, Tokyo, and Jakarta, travelers contribute less than 2.5\% of the check-ins.
Travelers are therefore a small minority where data is plentiful, and reach parity only where it is scarce, which is a bias of the platforms themselves.

For training POI recommenders, this means that traveler data cannot be obtained by choosing the right season or time window: a residential destination stays residential all year.
What matters is the platform and the type of destination, between which the imbalance ranges from 52 local check-ins per traveler check-in to fewer than one.
Recommendation outcome metrics are therefore comparable across data sets only if they are reported per group.

\subsection{Data Characteristics of POI Recommendation Data Sets}
\label{subsec:char-results}

\begin{figure}[tbp]
\centering
\includegraphics[width=\textwidth,height=0.88\textheight,keepaspectratio]{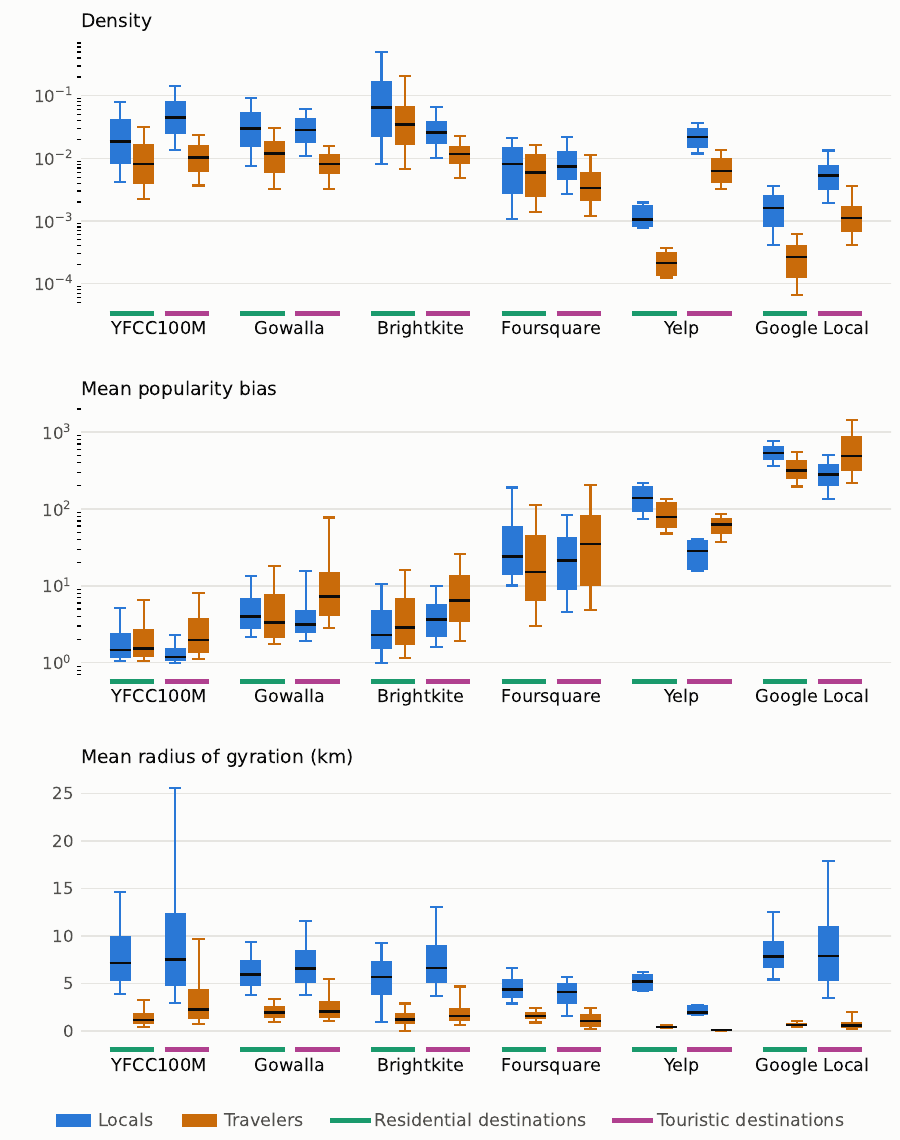}
\caption{\textbf{Data characteristics by destination type and user group.} One box per user-group--destination-type combination: color indicates the user group, and the bar below each pair of boxes the destination type (green: residential, magenta: touristic).
Each box summarizes the per-destination values of one data set; whiskers span the 10th to 90th percentile.}
\label{fig:tercile-characteristics}
\end{figure}

\autoref{fig:tercile-characteristics} shows the three data characteristics explained in \autoref{subsec:characteristics} per data set, providing answers to \ref{rq:characteristics}.
The density panel shows that the check-in matrices of travelers are sparser than those of locals in every data set, most markedly in the review-based data sets, Google Local and Yelp.
Travelers make few check-ins per destination, so their matrix rows are nearly empty and, as the popularity bias panel shows, concentrated on popular venues.
Within each 
group, %
differences between destination types are less pronounced.

The popularity bias panel further shows that travelers in the check-in-based data sets, i.e., Gowalla, Brightkite, and Foursquare, concentrate more interactions on the most visited venues, while in the review-based data sets, locals in residential destinations visit popular places more often than travelers. %

The radius of gyration panel shows the largest discrepancy: in the median destination of every data set, locals move within roughly four to eight kilometers of the center of their activity, the touristic destinations of Yelp being the exception with two kilometers, whereas travelers stay within about two kilometers and, in the review-based data sets, within less than one.

In summary, even when destinations are ranked by a data set's own notion of touristic intensity, \emph{who} the users are explains far more of the variation than \emph{what kind} of destination they are in.
This has consequences for training POI recommendation models. Compared with locals, travelers produce systematically sparser interaction rows, display a popularity bias that varies substantially by data set, and move within a spatially tighter radius.
Since locals also account for the majority of check-ins, any model trained on all users inherits mostly local behavior, even in touristic destinations.

\subsection{Effect of Data Set Preprocessing}
\label{subsec:preprocessing}

\begin{table}[t]
\centering
\caption{\textbf{$k$-core filtering removes most users and POIs, and per-destination filtering removes the travelers.}
Share of each data set's users, POIs, and check-ins that a $k$-core retains, and the share of travelers among the retained users and check-ins, when the core is computed once over the whole data set (\emph{Global}) or separately within every destination (\emph{Per destination}).
Rows marked -- give the unfiltered data.
Retained users are distinct users; the traveler share of users is taken over user--destination pairs.
}
\label{tab:kcore}
\footnotesize
\setlength{\tabcolsep}{3pt}
\input{tables/kcore_retention}
\end{table}

\begin{figure}[tbp]
\centering
\includegraphics[width=\textwidth]{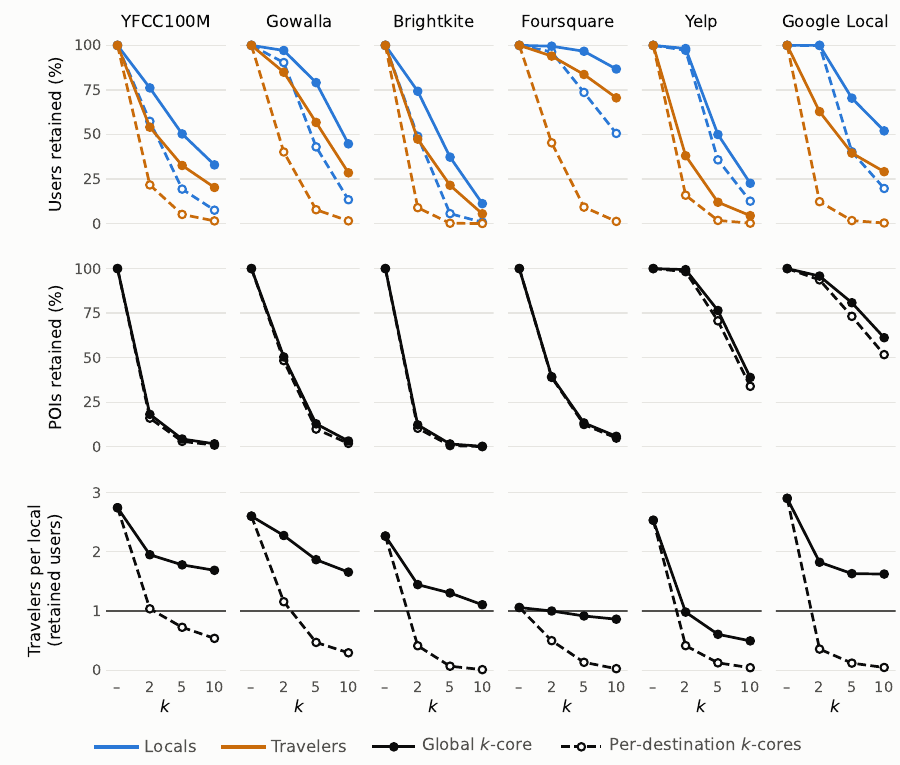}
\caption{\textbf{Travelers are filtered out before locals, most sharply when the $k$-core is computed per destination.}
Share of the unfiltered users of each user group (top) and of the unfiltered POIs (middle) that remains in the 2-, 5-, and 10-core; -- denotes the unfiltered data.
The bottom row gives the ratio between the two groups, i.e., the number of retained travelers per retained local; the horizontal line marks parity.
Users are counted per destination.}
\label{fig:kcore-segments}
\end{figure}

\autoref{tab:kcore} shows that the $k$-core filter removes far more than a fringe of inactive users, addressing \ref{rq:preprocessing}.
A global 10-core retains 67\% of Google Local check-ins, but only between 5\% (Brightkite) and 50\% (Foursquare) of those of the other data sets.
What is removed depends on the type of platform.
In the review-based data sets, most users wrote only a few reviews, so the global 10-core retains 11\% of 
Google Local users and 5\% of those of Yelp, but 61\% and 39\% of their POIs.
In the other four data sets, it is the POIs that disappear (middle row of \autoref{fig:kcore-segments}): the global 5-core retains at most 13\% of them and the 10-core at most 6\%.
By construction, the POIs that are removed are those with the fewest visitors, i.e., the long tail.
Computing the core per destination removes more in every data set, as the interactions that a user made elsewhere no longer count. The per-destination 10-core retains between 1\% (Brightkite) and 44\% (Google Local) of the check-ins.
The POIs are affected least by this choice: the two curves in the middle row of \autoref{fig:kcore-segments} nearly coincide, and the per-destination $k$-cores retain at most three percentage points fewer POIs than the global core in the four data sets that are not based on reviews, and at most ten in Yelp and Google Local.

The filter does not remove the two user groups evenly (\autoref{fig:kcore-segments}).
Under a global core, travelers are removed faster than locals: the 10-core retains 29\% of the travelers and 52\% of the locals in Google Local, and 71\% and 87\% in Foursquare.
Since a traveler's interactions at home and in other destinations count toward $k$, active users keep their trips, and the composition of the data shifts only moderately.
Before filtering, there are between 1.1 (Foursquare) and 2.9 (Google Local) travelers per local, while in the global 10-core, between 0.5 and 1.7 remain.
In the check-in-based data sets, the traveler share of the check-ins changes by about one percentage point at most (\autoref{tab:kcore}), whereas it falls from 31\% to 17\% in Google Local and from 30\% to 6\% in Yelp, where travelers are often users with very few reviews overall.

In contrast, per-destination $k$-cores, remove travelers almost entirely.
The per-destination 5-core retains fewer than 10\% of the travelers in every data set and the 10-core at most 1.5\%, while 6\% to 74\% and 1\% to 51\% of the locals remain, respectively.
Travelers make up 51\% to 74\% of the users before filtering, but at most 4\% of the users in the per-destination 10-core of Google Local, Brightkite, Foursquare, and Yelp, and 23\% and 35\% in those of Gowalla and YFCC100M.
The bottom row of \autoref{fig:kcore-segments} shows this as a collapse of the ratio between the two groups, which a global core largely preserves.
This means that the common practice of applying a $k$-core per destination eliminates nearly all signals produced by travelers to train POI recommender systems.

\begin{figure}[tbp]
\centering
\includegraphics[width=\textwidth]{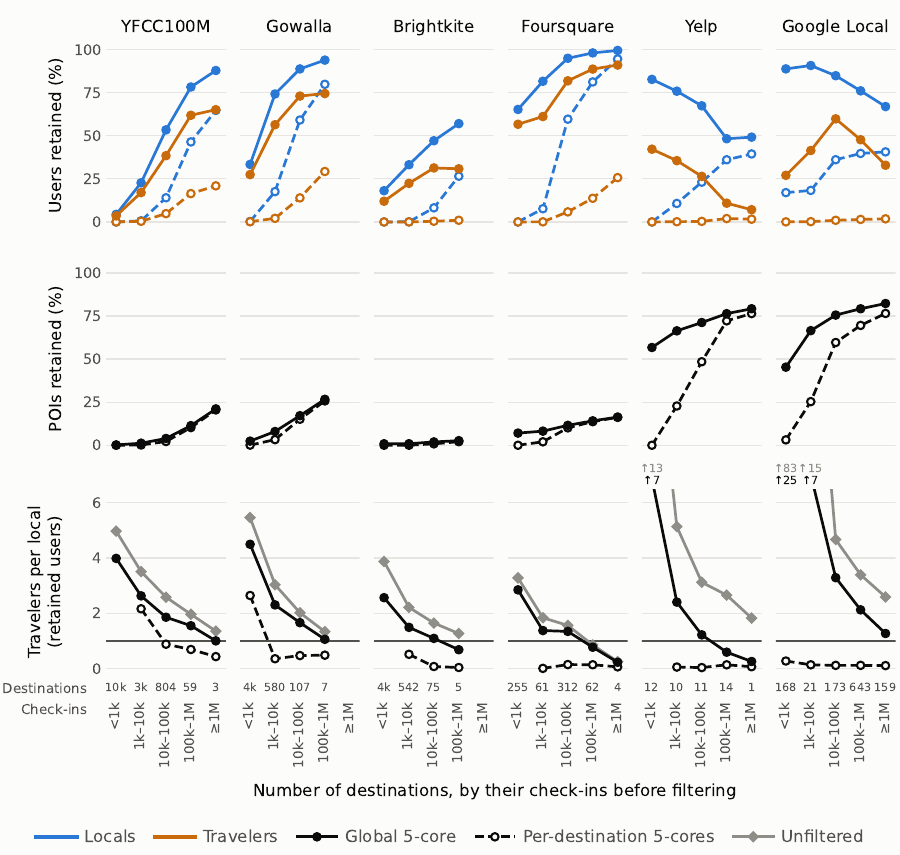}
\caption{\textbf{Small destinations do not survive a per-destination 5-core, and travelers do not survive it even in the largest ones.}
Share of the unfiltered users of each user group (top) and of the unfiltered POIs (middle) that remains in the global 5-core (solid) and in the per-destination 5-cores (dashed), by the number of check-ins the destination has in the data set.
The numbers directly below the panels give the number of destinations in each size class.
The bottom row gives the number of retained travelers per retained local, with the unfiltered ratio in gray; the horizontal line marks parity, values above the axis are written at its top, and the ratio is undefined where no local is retained.}
\label{fig:kcore-size}
\end{figure}

The per-destination setting also determines which destinations remain.
\autoref{fig:kcore-size} breaks the 5-core down by the size of the destination and Appendix~\ref{app:kcore-size} %
gives the same breakdown for $k = 2$ and $k = 10$.
Destinations with fewer than 10,000 check-ins rarely contain a core at all: fewer than 6\% of them keep any interaction in five data sets, and 5 of 22 do in Yelp.
In total, the per-destination 10-core leaves 244 of the 694 destinations in Foursquare, 112 of 13,063 in YFCC100M, 44 of 4,582 in Gowalla, and 3 of 5,108 in Brightkite.
The loss is not neutral with respect to tourism either: in every data set, fewer destinations in the touristic tercile of \autoref{subsec:characteristics} than in the residential tercile retain a per-destination 10-core, e.g., 42 of 146 compared with 116 of 147 in Foursquare.
Retention increases with the size of the destination, but the gap between the groups does not close.
Even in destinations with more than 100,000 check-ins, the per-destination 5-core retains only between 1\% and 29\% of travelers, compared with 27\% to 85\% of the locals.
A global core, in contrast, keeps travelers in destinations of all sizes, including the small ones where a per-destination $k$-core leaves nothing.
Only in the two review-based data sets does the share of users that the global core retains not grow with the size of the destination, since their large destinations have many users with very few reviews.

The percentage of POIs that remains grows with the size of the destination as well (middle row of \autoref{fig:kcore-size}).
In the four data sets that are not based on reviews, the global 5-core retains at most 8\% of the POIs in destinations with fewer than 10,000 check-ins, and no more than 27\% even in the largest ones.
In Yelp and Google Local, it retains between 45\% and 82\% of the POIs in every size class, whereas the per-destination 5-cores retain at most 3\% in destinations with fewer than 1,000 check-ins and about a quarter in those with 1,000 to 10,000.

In summary, $k$-core filtering is not neutral with respect to the two user groups.
A global core removes travelers somewhat faster than locals but largely preserves the balance between them, at least in the check-in-based data sets.
A per-destination $k$-core, the usual choice when a study selects a few large cities, yields data that consists almost exclusively of the interactions of locals, and results obtained on such data say little about recommending POIs to travelers, however touristic the destination is.

\subsection{Validation with Official Tourism Statistics}
\label{subsec:tourism-stats}
To validate whether the traveler share in the data sets reflects how touristic a destination is, we collected tourism statistics for the 50 largest cities in each of North America, Europe, and Asia.
Regions measure tourism differently, so we had to resort to the one metric that all of them report: visitors per year. %
For each destination, we searched the web, especially tourism board and municipal pages, for the most recent reported number of visitors, and kept a number only if we could open a page that stated it.
We excluded destinations without reliable visitor data, which was often the case in India, where only state-level statistics were available and would have inflated the count.
In total, we gathered dependable tourism data for 110 of the 150 destinations; Appendix~\ref{app:visitor-sources} lists them with their sources.
Although structured tourism statistics (e.g., arrivals or tourist bed nights) would be %
useful metrics for comparison, we could not rely on sources such as Eurostat, because this information was not available for all destinations.

For this validation, we computed Spearman's rank correlation between the share of travelers among a destination's users and the number of annual visitors per resident for all destinations with more than 1,000 check-ins.
We counted users rather than check-ins so that a few prolific users could not dominate a destination's share, and we used a rank correlation because the two metrics are not linearly related.
Yelp was omitted, as it covers too few of these destinations.
The correlations in \autoref{tab:corr-visitors-pc} range from low to moderate, and the best-correlating data set differs by continent.
The correlations of Foursquare and Gowalla are significant in North America and Europe, as is that of Brightkite in Europe, while YFCC100M is the only data set with a significant correlation across the 33 Asian destinations it covers.
In the review-based Google Local data set, which covers only the United States, the share of travelers is largely unrelated to the intensity of tourism.
The validation thus succeeds only in part: no data set's traveler share follows the intensity of tourism on all three continents, and none follows it closely.
How touristic a destination appears in a data set, which is also the basis of the destination types of \autoref{subsec:characteristics}, should therefore not be equated with how touristic it is according to official statistics.

\begin{table}[t]
\centering
\caption{\textbf{The traveler shares agree only weakly to moderately with official tourism statistics, and no data set agrees on all continents.}
Spearman rank correlations~$\rho$ between the share of travelers among each destination's users and the official number of annual visitors per resident, by data set and continent.
\emph{Global} pools the destinations of all three continents.
}
\label{tab:corr-visitors-pc}

\input{tables/corr_visitors_pc}
\end{table}

\section{Discussion}
\label{sec:discussion}

We analyzed six human mobility data sets that are widely used in POI recommendation research with respect to their suitability for this task.
Three findings challenge current practices and perceptions in the field:
First, the data sets cover thousands of destinations, but most of these have too few check-ins to train a recommender, and almost all of the well-covered ones are in North America, Europe, and Asia.
Second, the data of travelers and locals differs more than that of touristic and residential destinations, and locals produce most of the check-ins.
Third, $k$-core filtering shifts the balance further toward locals and, when computed per destination, removes nearly all travelers.

\subsection{Coverage Is Broad but Thin}
\label{subsec:disc-coverage}
With respect to \ref{rq:coverage}, the data sets cover thousands of destinations, but few of them well.
Very few destinations have more than 100,000 check-ins, and almost all of them are in North America, Europe, and Asia, which makes it hard to train complex recommendation models for destinations elsewhere.
Any method trained on this data in a transfer learning setup~\cite{Gupta2022} is therefore likely biased toward the overrepresented patterns of users in the Northern Hemisphere~\cite{Linxen2021}.
For POI recommendation, this is a substantial limitation, as many attractive destinations outside metropolitan centers are insufficiently covered, and patterns learned on the covered destinations cannot be assumed to transfer.

Coverage is also a matter of which users and POIs a data set contains, and this depends on how the data was collected.
None of the data sets stems from a recommender system; instead, the community has resorted to check-in-based mobility data.
Data sets released by commercial platforms such as Yelp reflect only the users of that platform, and the platforms shape the data through export filters that are often undocumented.
Scraped data sets such as Foursquare and Gowalla capture only an incomplete, public share of the interactions.
Likewise, the YFCC100M photo collection captures images that people thought worth photographing, geotagging, and publishing under a Creative Commons license.
Review-based data sets add two further distortions: their timestamps record when a review was written rather than when the venue was visited, and their content is skewed toward polarized experiences, both awful and outstanding.
Moreover, as the maps of New York City in \autoref{fig:nyc-maps} show, the type of data set affects which kinds of venues and urban spaces are covered.
Finally, the data sets are not comparable in time.
They differ both in when the data was collected and in the length of the period they cover.
This matters because tourist flows, platform terms of use, and user behavior change over time, and the collected data changes with them.
Hence, the available data sets differ widely in their characteristics, which are determined largely by the platform rather than by the destination.
This makes it a major challenge to develop recommendation models that are relevant in practice.

\subsection{User Groups Differ More Than Destination Types}
\label{subsec:disc-characteristics}
With respect to \ref{rq:characteristics}, the data characteristics differ more between travelers and locals than between touristic and residential destinations.
In every data set, the interactions of users classified as travelers are sparser and spatially tighter than those of locals.
In the check-in-based data sets, they are also more concentrated on popular venues.
A traveler in a residential destination thus behaves more like a traveler in a touristic destination than like a local of the same destination.

The two groups are also unequal in size.
Locals produce most of the check-ins wherever data is plentiful, and this imbalance is structural, not seasonal.
It ranges from 52 local check-ins per traveler check-in in the residential destinations of Foursquare to fewer than one in the touristic destinations of YFCC100M, but it hardly changes over the year.

The destination types in this comparison rest on the share of travelers in the data, which we validated against official tourism statistics (\autoref{subsec:tourism-stats}).
The validation succeeded only in part: the traveler shares agree weakly to moderately with the statistics, and no data set agrees with them on all three continents.
The traveler share of a destination therefore cannot be read as a measure of tourism there; it describes who uses a platform in that destination.
Accordingly, the touristic and residential destinations of our analysis are touristic or residential on the respective platform.
The main finding does not depend on this reading, as the difference between the two user groups exceeds the difference between the destination types regardless of how well the traveler share reflects actual tourism.

\subsection{Filtering per Destination Removes the Travelers}
\label{subsec:disc-preprocessing}
With respect to \ref{rq:preprocessing}, $k$-core filtering shifts the balance further toward locals, and how far depends on the scope over which the core is computed.
A core computed per destination removes nearly all travelers and most small and touristic destinations.
This is the usual choice when a study selects a few large cities, and results obtained on such data say little about recommending POIs to travelers, however touristic the destination is.
A core computed over the whole data set, in contrast, largely preserves the ratio between the two groups, at least in the check-in-based data sets.

The filter also thins out the POIs: in the four data sets that are not based on reviews, a 10-core keeps at most 6\% of them, and these are the most visited ones.
A recommender trained on such data can suggest only places that are already popular, which reinforces the rich-get-richer effect and runs against one of the motivations for using a recommender, namely to discover new content~\cite{DBLP:series/lncs/BothorelLPN18}.

\subsection{Implications for Training and Evaluation}
\label{subsec:implications}
Our analysis does not evaluate recommendation algorithms, but its findings bear directly on how they are trained and evaluated.
Both traveler and local behavior patterns are relevant to POI recommendation, yet most approaches still pool all users and learn from their interactions collectively.
Since locals produce most of the check-ins, any model trained on all users inherits mostly local behavior, even in touristic destinations.
Restricting the training data to the high season does not yield traveler data either, as the imbalance hardly changes over the year.
Therefore, two groups must be separated for training, as previously recommended~\cite{DBLP:conf/um/SanchezD22}.
More generally, user grouping should be considered in the definition, modeling, and evaluation of POI recommenders.
A recommender intended for travelers should be evaluated on travelers, and accuracy should be reported per group, since an aggregate metric is dominated by locals.
Finally, studies should extensively report which preprocessing steps were applied and what their consequences were in terms of data characteristics.

\subsection{Limitations}
\label{subsec:limitations}
Our separation of travelers and locals relies on a time-window heuristic, chosen because it is simple and applicable to all data sets.
As \citet{Kariryaa2018} note, all localness heuristics are imperfect, so some differences between the groups may stem from the classification itself.
In particular, the heuristic labels every user who first appears in the last 30 days of a collection period as a traveler, which inflates the traveler share at the end of fast-growing data sets such as Gowalla.
The reported data characteristics are based on the unprocessed data sets.
In practice, researchers typically remove some interactions, e.g., those at residences or those of users and items with too few interactions, to mitigate the cold-start problem.
Finally, the validation against official tourism statistics is a rough approximation.
It rests on visitors per year, the only tourism metric that all regions report, and the regions collect and report this data slightly differently.

\section{Conclusions}
\label{sec:conclusions}
In this paper, we have shown that the best-known data sets in the POI recommendation domain contain check-ins from destinations around the world, but hold too little information on most of them.
Almost all of the well-covered destinations are in North America, Europe, and Asia, so the rest of the world is underrepresented.
In every data set, locals generate most of the check-ins.
Travelers leave sparser data, stay closer to the center of their activity, and, in the check-in-based data sets, concentrate their check-ins on the most popular POIs.
These observations have significant implications for recommendation models, as most of them will be biased toward locals.
The bias grows when a $k$-core filter is applied, and a filter applied per destination excludes almost all travelers.
We have also validated the traveler shares against official tourism statistics, which are difficult to obtain consistently across destinations.
The two agree only weakly to moderately, and the best-matching data set differs by continent, so the share of travelers in a data set should not be read as a measure of tourism in a destination.

With this analysis, we do not intend to question the value of previous research based on these data sets.
Our intention is to highlight the risk of using them without analyzing their biases, limitations, and characteristics.
We hope that our findings encourage researchers and practitioners to collaborate on more reliable data to build better POI recommender systems, since outdated and sparse data sets have been identified as one reason why such systems are not yet widespread~\cite{BelloginDietzRicciSanchez2026,BelloginDietzRicciSanchez2026TTRS}.
Until then, whether the data is right depends less on which data set is chosen than on whether researchers know its characteristics and preprocess it to match the audience for which the recommender is built.

\begin{acks}
This work was supported by Grants PID2022-139131NB-I00 and PID2025-167968NB-I00 
(of MCIN/AEI/10.13039/501100011033) and by ``ERDF, a way of making Europe.''
\end{acks}

\bibliographystyle{ACM-Reference-Format}
\bibliography{bibliography}

\appendix

\section{Destination Size Under Other Core Sizes}
\label{app:kcore-size}

\begin{figure}[htbp]
\centering
\includegraphics[width=\textwidth,height=0.88\textheight,keepaspectratio]{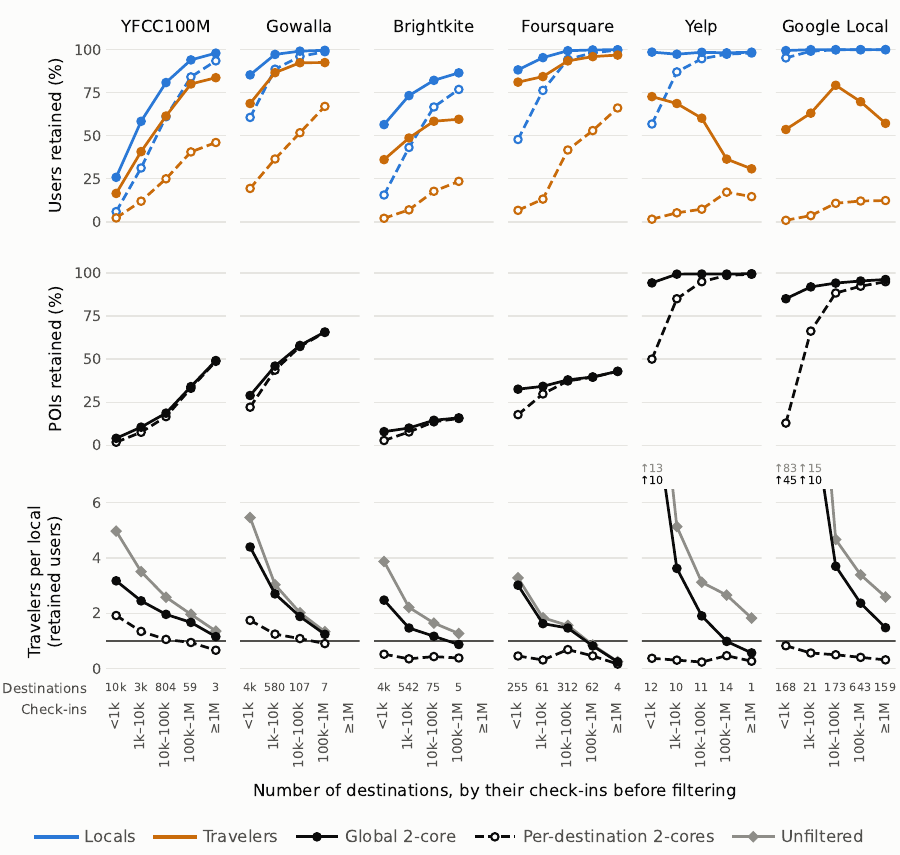}
\caption{\textbf{Retention by destination size in the 2-core.}
Same layout as \autoref{fig:kcore-size}, for the global 2-core (solid) and the per-destination 2-cores (dashed).}
\label{fig:kcore-size-k2}
\end{figure}

\begin{figure}[htbp]
\centering
\includegraphics[width=\textwidth,height=0.88\textheight,keepaspectratio]{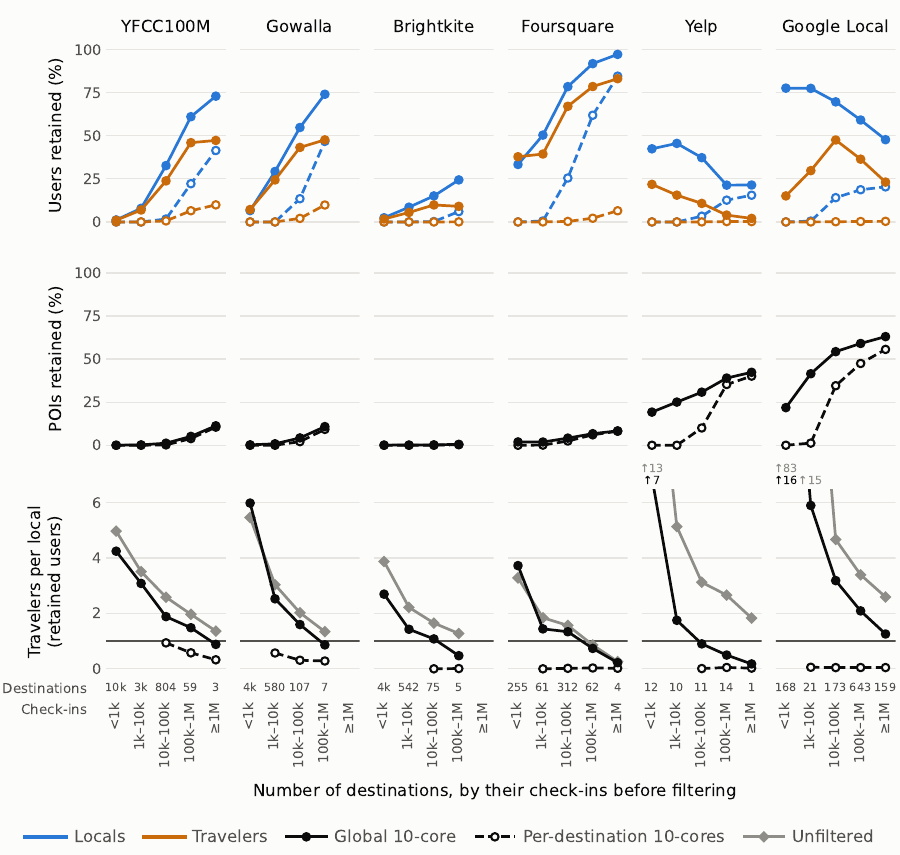}
\caption{\textbf{Retention by destination size in the 10-core.}
Same layout as \autoref{fig:kcore-size}, for the global 10-core (solid) and the per-destination 10-cores (dashed).}
\label{fig:kcore-size-k10}
\end{figure}

\autoref{fig:kcore-size-k2} and \autoref{fig:kcore-size-k10} repeat the breakdown of \autoref{fig:kcore-size} by destination size for the per-destination 2-core and 10-core, respectively.

\clearpage
\section{Sources of the Tourism Statistics}
\label{app:visitor-sources}

\autoref{tab:visitor-sources} lists the 110 destinations that enter the validation in \autoref{subsec:tourism-stats}, together with the number of visitors per year, the year this number refers to, and the sources we took it from.
All sources were last accessed in November 2026.

\newcommand{\visitorsourcescaption}{\textbf{Sources of the official tourism statistics.}
Visitors per year in millions for the 110 destinations with reliable visitor data, by continent.}
\newcommand{\visitorsourcescontinued}{\textbf{Sources of the official tourism statistics} (continued).}
\input{tables/visitor_sources}

\end{document}

%% file: tables/dataset_overview.tex
\begin{tabular}{lllllll}
\toprule
 & YFCC100M & Gowalla & Brightkite & Foursquare & Yelp & Google Local \\
\midrule
Interaction & Geotagged photo & Check-in & Check-in & Check-in & Review, tip & Review \\
Explicit rating & -- & -- & -- & -- & 1--5 stars & 1--5 stars \\
Published by & Yahoo Webscope & SNAP & SNAP & Yang et al. & Yelp & McAuley Lab \\
Period & 2004--2014 & 02/2009--10/2010 & 04/2008--10/2010 & 04/2012--09/2013 & 2005--2022 & until 09/2021 \\
Coverage & Global & Global & Global & Global & 11 N.\,Am. metros & USA \\
\midrule
Check-ins & 48.2M & 6.4M & 4.5M & 33.3M & 7.9M & 662.1M \\
Users & 214.2k & 107.1k & 50.7k & 266.9k & 2M & 113.6M \\
POIs & 4.8M & 1.3M & 772.8k & 3.7M & 150.3k & 5M \\
\bottomrule
\end{tabular}

%% file: tables/region_model.tex
\begin{tabularx}{\textwidth}{l r r r r l *{7}{>{\raggedleft\arraybackslash}X}}
\toprule
 & & & \multicolumn{2}{c}{\textbf{Dist. to center}} & & \multicolumn{7}{c}{\textbf{Destinations and their check-ins}} \\
\cmidrule(lr){4-5}\cmidrule(lr){7-13}
\textbf{Data set} & Check-ins & Places & Median & $<$25\,km & & All & Africa & Asia & Europe & N.\,Am. & Oceania & S.\,Am. \\
\midrule
\multirow{2}{*}{\textbf{YFCC100M}} & \multirow{2}{*}{48.2\,M} & \multirow{2}{*}{27,591} & \multirow{2}{*}{7.5\,km} & \multirow{2}{*}{82.9\%} & Destinations & 13,063 & 2,081 & 4,692 & 2,613 & 1,657 & 137 & 1,883 \\
 & & & & & Median check-ins & 116 & 30 & 46 & 913 & 2,469 & 3,403 & 66 \\
\midrule
\multirow{2}{*}{\textbf{Gowalla}} & \multirow{2}{*}{6.4\,M} & \multirow{2}{*}{12,612} & \multirow{2}{*}{6.0\,km} & \multirow{2}{*}{94.4\%} & Destinations & 4,582 & 197 & 1,042 & 1,700 & 1,289 & 106 & 248 \\
 & & & & & Median check-ins & 40 & 3 & 8 & 54 & 310 & 26 & 4 \\
\midrule
\multirow{2}{*}{\textbf{Brightkite}} & \multirow{2}{*}{4.5\,M} & \multirow{2}{*}{13,096} & \multirow{2}{*}{7.0\,km} & \multirow{2}{*}{92.7\%} & Destinations & 5,108 & 342 & 1,222 & 1,668 & 1,362 & 125 & 389 \\
 & & & & & Median check-ins & 23 & 3 & 7 & 24 & 240 & 41 & 3 \\
\midrule
\multirow{2}{*}{\textbf{Foursquare}} & \multirow{2}{*}{33.3\,M} & \multirow{2}{*}{4,641} & \multirow{2}{*}{6.2\,km} & \multirow{2}{*}{99.6\%} & Destinations & 694 & 12 & 228 & 168 & 191 & 12 & 83 \\
 & & & & & Median check-ins & 11,698 & 11,960 & 12,650 & 10,596 & 6,630 & 8,494 & 19,309 \\
\midrule
\multirow{2}{*}{\textbf{Yelp}} & \multirow{2}{*}{7.9\,M} & \multirow{2}{*}{183} & \multirow{2}{*}{6.2\,km} & \multirow{2}{*}{96.1\%} & Destinations & 48 & -- & -- & -- & 48 & -- & -- \\
 & & & & & Median check-ins & 13,910 & -- & -- & -- & 13,910 & -- & -- \\
\midrule
\multirow{2}{*}{\textbf{Google Local}} & \multirow{2}{*}{662.1\,M} & \multirow{2}{*}{3,366} & \multirow{2}{*}{11.4\,km} & \multirow{2}{*}{87.1\%} & Destinations & 1,164 & 8 & 17 & 35 & 1,083 & 11 & 10 \\
 & & & & & Median check-ins & 205,458 & 4 & 6 & 8 & 230,966 & 148 & 12 \\
\bottomrule
\end{tabularx}

%% file: tables/kcore_retention.tex
\begin{tabularx}{\textwidth}{l@{\hspace{0.6em}}r*{10}{>{\raggedleft\arraybackslash}X}}
\toprule
 & & \multicolumn{5}{c}{\textbf{Global}} & \multicolumn{5}{c}{\textbf{Per destination}} \\
\cmidrule(lr){3-7}\cmidrule(lr){8-12}
 & & \multicolumn{3}{c}{Retained (\%)} & \multicolumn{2}{c}{Travelers (\%)} & \multicolumn{3}{c}{Retained (\%)} & \multicolumn{2}{c}{Travelers (\%)} \\
\cmidrule(lr){3-5}\cmidrule(lr){6-7}\cmidrule(lr){8-10}\cmidrule(lr){11-12}
\textbf{Data set} & $k$ & Users & POIs & Check-ins & Users & Check-ins & Users & POIs & Check-ins & Users & Check-ins \\
\midrule
\multirow{4}{*}{\textbf{YFCC100M}} & -- &  &  &  & 73.3 & 29.3 &  &  &  & 73.3 & 29.3 \\
 & 2 & 55.3 & 18.2 & 54.6 & 66.1 & 28.9 & 48.1 & 16.0 & 46.1 & 50.9 & 22.2 \\
 & 5 & 30.5 & 4.3 & 33.9 & 64.0 & 29.2 & 22.3 & 3.0 & 23.2 & 42.0 & 20.0 \\
 & 10 & 17.5 & 1.6 & 22.6 & 62.8 & 29.2 & 10.6 & 0.9 & 12.4 & 34.9 & 17.6 \\
\midrule
\multirow{4}{*}{\textbf{Gowalla}} & -- &  &  &  & 72.2 & 22.5 &  &  &  & 72.2 & 22.5 \\
 & 2 & 87.7 & 50.4 & 82.1 & 69.5 & 22.2 & 85.4 & 48.3 & 78.9 & 53.6 & 19.8 \\
 & 5 & 59.9 & 12.8 & 48.4 & 65.1 & 22.1 & 48.9 & 9.9 & 38.5 & 31.9 & 15.3 \\
 & 10 & 27.9 & 3.2 & 24.6 & 62.4 & 21.4 & 16.8 & 1.9 & 15.0 & 22.7 & 12.7 \\
\midrule
\multirow{4}{*}{\textbf{Brightkite}} & -- &  &  &  & 69.4 & 10.5 &  &  &  & 69.4 & 10.5 \\
 & 2 & 53.1 & 12.3 & 41.9 & 59.1 & 10.4 & 42.6 & 10.4 & 33.3 & 29.2 & 5.4 \\
 & 5 & 17.3 & 1.5 & 16.3 & 56.6 & 11.2 & 6.5 & 0.6 & 6.2 & 6.3 & 1.4 \\
 & 10 & 3.5 & 0.2 & 5.2 & 52.5 & 9.5 & 0.9 & 0.1 & 1.1 & 0.9 & 0.2 \\
\midrule
\multirow{4}{*}{\textbf{Foursquare}} & -- &  &  &  & 51.4 & 4.1 &  &  &  & 51.4 & 4.1 \\
 & 2 & 98.0 & 39.3 & 79.5 & 50.0 & 4.5 & 97.5 & 38.9 & 78.7 & 33.2 & 3.7 \\
 & 5 & 92.5 & 13.3 & 61.7 & 47.8 & 4.8 & 89.6 & 12.5 & 58.3 & 11.7 & 2.0 \\
 & 10 & 80.4 & 5.8 & 49.5 & 46.3 & 4.7 & 71.2 & 4.8 & 42.9 & 2.4 & 0.7 \\
\midrule
\multirow{4}{*}{\textbf{Yelp}} & -- &  &  &  & 71.7 & 29.7 &  &  &  & 71.7 & 29.7 \\
 & 2 & 45.2 & 99.4 & 85.6 & 49.5 & 18.3 & 41.0 & 98.3 & 80.4 & 29.3 & 13.2 \\
 & 5 & 15.0 & 76.5 & 63.3 & 37.7 & 9.8 & 12.6 & 70.7 & 55.7 & 11.0 & 5.1 \\
 & 10 & 5.4 & 38.9 & 41.9 & 33.1 & 5.7 & 4.2 & 33.9 & 34.7 & 4.0 & 1.8 \\
\midrule
\multirow{4}{*}{\textbf{Google Local}} & -- &  &  &  & 74.4 & 30.9 &  &  &  & 74.4 & 30.9 \\
 & 2 & 47.8 & 95.8 & 90.9 & 64.6 & 24.0 & 38.1 & 93.6 & 78.5 & 26.3 & 12.0 \\
 & 5 & 19.8 & 80.8 & 78.0 & 62.0 & 19.4 & 14.7 & 73.2 & 58.7 & 10.6 & 5.4 \\
 & 10 & 11.1 & 61.2 & 67.1 & 61.9 & 17.2 & 7.8 & 51.7 & 44.5 & 4.3 & 2.6 \\
\bottomrule
\end{tabularx}

%% file: tables/corr_visitors_pc.tex
\begin{tabularx}{\textwidth}{ll*{5}{>{\raggedleft\arraybackslash}X}}
\toprule
 & & \textbf{YFCC100M} & \textbf{Gowalla} & \textbf{Brightkite} & \textbf{Foursquare} & \textbf{Google Local} \\
\midrule
\multirow{2}{*}{\textbf{\shortstack[l]{North\\America}}} & $\rho$ & $0.06$ & $0.53^{**}$ & $0.03$ & $0.36^{*}$ & $-0.11$ \\
 & \# & 36 & 32 & 33 & 31 & 27 \\
\midrule
\multirow{2}{*}{\textbf{Europe}} & $\rho$ & $0.10$ & $0.42^{*}$ & $0.47^{**}$ & $0.61^{***}$ & -- \\
 & \# & 39 & 34 & 32 & 35 & 0 \\
\midrule
\multirow{2}{*}{\textbf{Asia}} & $\rho$ & $0.45^{**}$ & $0.27$ & $-0.12$ & $0.06$ & -- \\
 & \# & 33 & 17 & 19 & 17 & 0 \\
\midrule
\midrule
\multirow{2}{*}{\textbf{Global}} & $\rho$ & $0.12$ & $0.31^{**}$ & $0.08$ & $0.20$ & $-0.11$ \\
 & \# & 108 & 83 & 84 & 83 & 27 \\
\bottomrule
\end{tabularx}

\smallskip

{\footnotesize \#: number of cities; correlation significance: $^{*}\,p<0.05$, $^{**}\,p<0.01$, $^{***}\,p<0.001$.}

%% file: tables/visitor_sources.tex
\begin{table}[!htbp]
\centering
\caption{\visitorsourcescaption}
\label{tab:visitor-sources}
\footnotesize\renewcommand{\arraystretch}{0.95}
\begin{tabular}{@{}l l r r l@{}}
\toprule
\textbf{Destination} & & \textbf{Visitors} & \textbf{Year} & \textbf{Sources} \\
\midrule
\multicolumn{5}{@{}l}{\textbf{North America} (36 destinations)} \\
\addlinespace
Anaheim & US & 26.5 & 2025 & \href{https://www.visitanaheim.org/articles/post/anaheims-record-tourism-year-reflects-rise-of-the-always-on-destination/}{visitanaheim.org} \\
Baltimore & US & 28.7 & 2025 & \href{https://baltimore.org/about-us/}{baltimore.org} \\
Boston & US & 40.9 & 2025 & \href{https://www.meetboston.com/press-room/statistics-and-reports/}{meetboston.com} \\
Calgary & CA & 10.5 & 2025 & \href{https://tourism-calgary-production.tor1.cdn.digitaloceanspaces.com/files/industry/tc-annual-report-2025.pdf}{digitaloceanspaces.com} \\
Chicago & US & 56.8 & 2025 & \href{https://www.choosechicago.com/press-media/press-releases/chicago-welcomes-56-8-million-tourists-in-2025-generating-a-record-breaking-21-5-billion-in-spending/}{choosechicago.com} \\
Dallas & US & 27.7 & 2024 & \href{https://web.archive.org/web/20260307020946/https://www.visitdallas.com/about/press/press-releases/dallas-tourism-reaches-new-heights-as-city-steps-onto-the-global-stage/}{archive.org} \\
Denver & US & 37.6 & 2025 & \href{https://visitdenver.com/articles/post/tourism-in-denver-increased-in-2025/}{visitdenver.com} \\
Detroit & US & 19.0 & 2024 & \href{https://wrif.com/2025/05/13/visit-detroit-bolsters-love-for-the-city-during-hometown-tourist-day/}{wrif.com}, \href{https://visit-detroit.s3.amazonaws.com/images/Visit-Detroit-Annual-Meeting_12725-1_Final-PDF-1-28-25-compressed.pdf}{amazonaws.com} \\
Fort Lauderdale & US & 20.9 & 2025 & \href{https://www.visitlauderdale.com/media/press-releases-and-resources/post/tourism-fuels-broward-countys-economy-with-strong-start-to-2026/}{visitlauderdale.com} \\
Fort Worth & US & 11.5 & 2024 & \href{https://www.fortworth.com/articles/post/visit-fort-worth-celebrates-tourism-growth-35-billion-economic-impact/}{fortworth.com} \\
Houston & US & 53.9 & 2024 & \href{https://www.houstonfirst.com/news/visitors-to-city-of-houston-spent-nearly-11-billion-in-24}{houstonfirst.com}, \href{https://houstontx.gov/moc/2025/54-million-visitors-to-houston.html}{houstontx.gov} \\
Indianapolis & US & 30.5 & 2025 & \href{https://www.wrtv.com/news/local-news/visit-indys-state-of-tourism-says-2025-shattered-records-and-announced-whats-ahead-in-2026/}{wrtv.com} \\
Las Vegas & US & 38.5 & 2025 & \href{https://www.lvcva.com/research/}{lvcva.com} \\
León de los Aldama & MX & 5.0 & 2025 & \href{https://www.publimetro.com.mx/guanajuato/2026/10/07/recibe-leon-a-mas-de-4-millones-de-turistas-en-el-ultimo-ano/}{publimetro.com.mx} \\
Los Angeles & US & 49.5 & 2025 & \href{https://www.discoverlosangeles.com/visitors-to-los-angeles-generated-426-billion-in-business-sales-and-supported-more-than-530000-jobs}{discoverlosangeles.com}, \href{https://www.smdp.com/los-angeles-tourism-generated-42-6-billion-in-2025-the-next-test-is-turning-global-attention-into-lasting-growth/}{smdp.com} \\
Mérida & MX & 2.3 & 2025 & \href{https://www.poresto.com/yucatan/2026/2/11/entre-aeropuertos-llenos-y-piramides-abarrotadas-yucatan-cerro-2025-como-uno-de-los-destinos-mas-visitados-de-mexico.html}{poresto.com} \\
Mexico City & MX & 14.4 & 2024 & \href{https://www.tourism-review.com/mexico-citys-tourism-focuses-on-sustainability-and-culinary-experience-news14888}{tourism-review.com} \\
Miami & US & 28.3 & 2025 & \href{https://www.gmcvb.com/press/miami-press-releases/gmcvb-reports-strong-tourism}{gmcvb.com} \\
Minneapolis & US & 34.5 & 2018 & \href{https://www.minneapolis.org/media/news-releases/minneapolis-st-paul-sets-visitor-record-2018/}{minneapolis.org} \\
Montréal & CA & 11.9 & 2025 & \href{https://www.tourmag.com/Cyclisme-F1-et-festivals-Montreal-sort-le-grand-jeu-pour-2026_a130580.html}{tourmag.com}, \href{https://www.noovo.info/nouvelles/economie/article/montreal-a-recu-un-nombre-record-de-visiteurs-canadiens-en-2025/}{noovo.info} \\
New York City & US & 65.0 & 2025 & \href{https://business.nyctourism.com/press-media/press-releases/NYC-Tourism-Annual-Report-March-2026}{nyctourism.com} \\
Ottawa & CA & 9.8 & 2023 & \href{https://obj.ca/ottawa-tourism-provided-3-1b-in-2023-gaining-momentum/}{obj.ca} \\
Philadelphia & US & 26.6 & 2024 & \href{https://whyy.org/articles/philadelphia-international-visitors-canadian-decrease-tourism-2025/}{whyy.org} \\
Phoenix & US & 20.8 & 2024 & \href{https://assets.simpleviewinc.com/simpleview/image/upload/v1/clients/phoenix/Press_Release_Tourism_Economics_2024_Data_3f654ef6-576d-456c-9d95-789ae5038831.pdf}{simpleviewinc.com}, \href{https://ktar.com/arizona-news/phoenix-tourism/5732575/}{ktar.com} \\
Portland & US & 12.3 & 2024 & \href{https://www.travelportland.com/wp-content/uploads/2025/05/PDX_2024p_2025-03-24.pdf}{travelportland.com} \\
Puebla & MX & 3.0 & 2024 & \href{https://www.pueblaonline.com.mx/2025/actualidad/turismo/ciudad-de-puebla-recibio-3-millones-de-visitantes-en-2024/90332/}{pueblaonline.com.mx} \\
Sacramento & US & 15.0 & 2024 & \href{https://www.comstocksmag.com/longreads/can-sacramento-become-tourist-destination}{comstocksmag.com} \\
San Antonio & US & 37.6 & 2023 & \href{https://www.visitsanantonio.com/media-news-releases/post/san-antonio-tourism-welcomes-3765m-visitors-boosting-economy-with-215b-impact-in-2023/}{visitsanantonio.com} \\
San Diego & US & 32.5 & 2024 & \href{https://www.sandiego.org/about/industry-research}{sandiego.org}, \href{https://timesofsandiego.com/life/2024/11/17/san-diego-welcomed-32-million-visitors-reached-22-billion-in-economic-impact/}{timesofsandiego.com} \\
San Francisco & US & 23.7 & 2025 & \href{https://www.sftravel.com/media/press-release/san-francisco-travel-reports-visitor-spending-milestone-projects-continued}{sftravel.com} \\
Seattle & US & 39.7 & 2025 & \href{https://visitseattle.org/press/press-releases/visit-seattle-2025-annual-meeting-data/}{visitseattle.org} \\
Tijuana & MX & 9.4 & 2024 & \href{https://www.afntijuana.info/informacion_general/164852_visitaron_tijuana_mas_de_9_millones_de_turistas_en_2024_aseguran}{afntijuana.info} \\
Toronto & CA & 9.0 & 2024 & \href{https://www.destinationtoronto.com/media/media-blog/post/9-million-visitors-spent-a-record-88-billion-in-toronto-in-2024/}{destinationtoronto.com} \\
Vancouver & CA & 11.3 & 2024 & \href{https://cdn.sanity.io/files/flus6j8v/production/66fe23f096493a0a217d1a1d1dcca5b6314a00dc.pdf}{sanity.io} \\
Washington & US & 27.2 & 2025 & \href{https://washington.org/press/washington-dc-sees-slight-growth-visitation-2025-record-economic-impact-tourism}{washington.org} \\
Zapopan & MX & 16.5 & 2025 & \href{https://www.eluniversal.com.mx/estados/guadalajara-se-presenta-en-la-fitur-2026-como-un-referente-economico-cultural-y-turistico/}{eluniversal.com.mx} \\
\addlinespace
\multicolumn{5}{@{}l}{\textbf{Europe} (39 destinations)} \\
\addlinespace
Amsterdam & NL & 9.5 & 2025 & \href{https://www.cbs.nl/en-gb/news/2026/16/fewer-overnight-stays-by-dutch-guests-more-international-visitors-in-2025}{cbs.nl} \\
Antwerp & BE & 1.7 & 2025 & \href{https://www.vlaanderen.be/statistiek-vlaanderen/toerisme/aankomsten-door-verblijfstoeristen}{vlaanderen.be} \\
Barcelona & ES & 12.6 & 2024 & \href{https://ajuntament.barcelona.cat/turisme/sites/default/files/2025-01/informe-dactivitat-turistica-desembre-2024-any-2024.pdf}{barcelona.cat} \\
Belgrade & RS & 1.5 & 2025 & \href{https://mto.gov.rs/extfile/sr/13805/2025\%20\%C5\%A1ira\%20verzija.docx}{mto.gov.rs} \\
Berlin & DE & 12.4 & 2025 & \href{https://www.berlin.de/sen/web/presse/pressemitteilungen/2026/pressemitteilung.1644631.php}{berlin.de}, \href{https://about.visitberlin.de/en/press/press-releases/tourism-annual-review-2025-berlin-maintains-its-leading-position-europe}{visitberlin.de} \\
Birmingham & GB & 101.5 & 2024 & \href{https://www.wmca.org.uk/news/101-million-reasons-to-visit-the-west-midlands-as-region-celebrates-new-record-year-for-tourism/}{wmca.org.uk} \\
Brussels & BE & 3.7 & 2025 & \href{https://www.ceicdata.com/en/belgium/visitor-arrivals-annual/visitor-arrivals-brussels}{ceicdata.com} \\
Bucharest & RO & 2.0 & 2025 & \href{https://newsweek.ro/actualitate/13900000-de-turisti-s-au-cazat-in-romania-anul-trecut-ce-au-vizitat}{newsweek.ro}, \href{https://economedia.ro/sosirile-inregistrate-in-structurile-de-cazare-din-romania-au-scazut-in-2025.html}{economedia.ro} \\
Budapest & HU & 7.7 & 2025 & \href{https://www.ksh.hu/stadat_files/tur/en/tur0086.html}{ksh.hu} \\
Dortmund & DE & 1.0 & 2025 & \href{https://www.dortmund.de/dortmund/projekte/rathaus/verwaltung/dortmunder-statistik/downloads/06_03_gaeste_uebernachtungen.pdf}{dortmund.de} \\
\bottomrule
\end{tabular}
\end{table}

\begin{table}[p]
\centering
\ContinuedFloat
\caption[]{\visitorsourcescontinued}
\footnotesize\renewcommand{\arraystretch}{0.95}
\begin{tabular}{@{}l l r r l@{}}
\toprule
\textbf{Destination} & & \textbf{Visitors} & \textbf{Year} & \textbf{Sources} \\
\midrule
Dublin & IE & 7.2 & 2024 & \href{https://web.archive.org/web/20250829051729/https://www.failteireland.ie/FailteIreland/media/WebsiteStructure/Documents/Research/Key\%20Tourism\%20Facts\%20and\%20Figures\%202024/FI_Key-Tourism-Facts-2024_Dublin.pdf}{archive.org} \\
Düsseldorf & DE & 3.5 & 2025 & \href{https://www.visitduesseldorf.de/business/kontakt/medienservice/pressemitteilungen/duesseldorf-erreicht-2025-erneut-uebernachtungsrekord}{visitduesseldorf.de} \\
Essen & DE & 1.0 & 2024 & \href{https://www.essen.de/meldungen/pressemeldung_1552903.de.html}{essen.de} \\
Frankfurt am Main & DE & 6.4 & 2025 & \href{https://www.visitfrankfurt.travel/presse/pressemeldungen/details/gaeste-und-uebernachtungszahlen-frankfurt-am-main-2025}{visitfrankfurt.travel} \\
Glasgow & GB & 4.7 & 2024 & \href{https://www.glasgowlife.org.uk/news/tourism-in-glasgow-continues-to-thrive-2024-data-demonstrates-increased-visitor-numbers-and-spend}{glasgowlife.org.uk} \\
Hamburg & DE & 8.0 & 2025 & \href{https://www.statistik-nord.de/fileadmin/Dokumente/SI26_024.pdf}{statistik-nord.de} \\
Katowice & PL & 0.5 & 2025 & \href{https://bdl.stat.gov.pl/api/v1/data/by-unit/012414869000?var-id=40909&var-id=40928}{stat.gov.pl} \\
Köln & DE & 4.2 & 2025 & \href{https://www.cologne-tourism.com/service/press/news/detail/results-for-2025-tourism-in-cologne-continues-its-success-story}{cologne-tourism.com} \\
Kyiv & UA & 1.8 & 2024 & \href{https://minio.kyivcity.gov.ua/kyivcity/sites/43/uploaded-files/2022-2024-zaklyuchniy.pdf}{kyivcity.gov.ua} \\
Leeds & GB & 31.7 & 2023 & \href{https://democracy.leeds.gov.uk/documents/s263932/Visitor\%20economy\%20report\%20to\%20Scrutiny\%20Board\%20v3.0.pdf}{leeds.gov.uk} \\
Liverpool & GB & 6.0 & 2025 & \href{https://liverpoolcityregiondp.com/2026/08/17/liverpool-city-region-visitor-economy-hits-record-6-8bn-as-tourism-growth-surges/}{liverpoolcityregiondp.com} \\
London & GB & 36.0 & 2024 & \href{https://data.london.gov.uk/download/2j81l/sg4/Tourism-in-London-Recent-Trends.pdf}{london.gov.uk} \\
Madrid & ES & 11.2 & 2024 & \href{https://www.madrid-destino.com/en/press/madrid-winds-its-best-year-yet-tourism-and-strengthens-its-international-profile-2025}{madrid-destino.com} \\
Manchester & GB & 7.2 & 2024 & \href{https://marketingmanchester.com/mm-1-stop-tourism-intelligence-factsheet-january-2026-v2.pdf}{marketingmanchester.com} \\
Milan & IT & 8.2 & 2024 & \href{https://www.assolombarda.it/centro-studi/osservatorio-turismo-2025}{assolombarda.it}, \href{https://www.statista.com/statistics/1097039/domestic-arrivals-in-tourist-accommodations-in-milan-province/}{statista.com} \\
Minsk & BY & 1.0 & 2024 & \href{https://belarustourism.by/en/news/minsk-hotel-occupancy-at-67-2-in-january-july-2025/}{belarustourism.by}, \href{https://neg.by/novosti/otkrytj/minskie-gostinitsy-zagruzheny-maksimalno-spros-rastet-a-investory-gotovy-stroit-novye-oteli/}{neg.by} \\
Moscow & RU & 26.5 & 2025 & \href{https://www.rbc.ru/rbcfreenews/69b409d99a7947b82520a66d}{rbc.ru} \\
Munich & DE & 9.3 & 2025 & \href{https://stadt.muenchen.de/dam/jcr:5f2d8099-a15c-45f1-8379-a7fe86f76ca6/jt260521.pdf}{muenchen.de} \\
Newcastle upon Tyne & GB & 10.7 & 2024 & \href{https://destination-northeast.files.svdcdn.com/production/Quarterly-research-report-spring-2025.pdf}{svdcdn.com} \\
Paris & FR & 48.7 & 2024 & \href{https://www.chooseparisregion.org/sites/default/files/pdf/About\%20us/Press\%20releases/20250320-CommuniquePresse-BilanFrequentationTouristique2024-IDF-ENUS.pdf}{chooseparisregion.org} \\
Prague & CZ & 8.3 & 2025 & \href{https://csu.gov.cz/pha/cestovni-ruch-v-praze-v-roce-2025-opet-posunul-rekordy-v-poctu-hostu-i-poctu-prenocovani}{csu.gov.cz} \\
Rome & IT & 22.9 & 2025 & \href{https://www.turismoroma.it/en/news/record-tourism-rome-2025}{turismoroma.it} \\
Rotterdam & NL & 1.8 & 2025 & \href{https://opendata.cbs.nl/ODataApi/odata/82061ENG/TypedDataSet?$filter=Regions\%20eq\%20'GM0599'\%20and\%20Periods\%20eq\%20'2025JJ00'}{cbs.nl} \\
Saint Petersburg & RU & 12.5 & 2025 & \href{https://www.tourdom.ru/news/peterburg-prinyal-12-5-milliona-turistov-v-2025-godu.html}{tourdom.ru} \\
Stuttgart & DE & 2.4 & 2025 & \href{https://presse.stuttgart-tourist.de/_Resources/Persistent/c/b/b/3/cbb38c5c671f5c1afa7d3d88c737f6d72f8b9ac0/PM-Tourismusbilanz\%202025.pdf}{stuttgart-tourist.de} \\
Valencia & ES & 2.4 & 2025 & \href{https://fundacion.visitvalencia.com/sites/default/files/media/downloadable-file/files/Folleto_Estadisticas_2025.pdf}{visitvalencia.com} \\
Vienna & AT & 8.6 & 2025 & \href{https://www.wko.at/wien/zahlen-daten-fakten/ankuenfte-und-naechtigungen-insgesamt1985-bis-2025.pdf}{wko.at}, \href{https://b2b.wien.info/resource/blob/323742/949c5f3251c81d60c54533bcf63ac727/quartalsreporting-de-data.pdf}{wien.info} \\
Warsaw & PL & 12.2 & 2024 & \href{https://wot.waw.pl/en/project/warszawa-bije-rekordy-odwiedzin/}{wot.waw.pl} \\
Yekaterinburg & RU & 2.2 & 2025 & \href{https://fedpress.ru/news/66/society/3421000}{fedpress.ru} \\
\addlinespace
\multicolumn{5}{@{}l}{\textbf{Asia} (35 destinations)} \\
\addlinespace
Bangkok & TH & 57.7 & 2024 & \href{https://www.nso.go.th/nsoweb/downloadFile/stat_main_nso/FgpN/file_th}{nso.go.th} \\
Beijing & CN & 390.0 & 2025 & \href{https://www.visitbeijing.com.cn/article/4SE83tnnBCn}{visitbeijing.com.cn}, \href{https://www.news.cn/politics/20260116/532bcb2df7c949649636107f601b86fc/c.html}{news.cn} \\
Chengdu & CN & 306.0 & 2024 & \href{https://www.gochengdu.cn/en/article/column_167178957864514/4352}{gochengdu.cn}, \href{https://www.ceicdata.com/en/china/domestic-tourist-prefecture-level-city/cn-domestic-tourist-sichuan-chengdu}{ceicdata.com} \\
Chennai & IN & 15.0 & 2022 & \href{https://des.tn.gov.in/sites/default/files/2025-07/40.TOURISM.pdf}{tn.gov.in} \\
Chongqing & CN & 2.1 & 2025 & \href{https://www.ceicdata.com/en/china/tourism-chongqing/chongqing-visitor-arrival}{ceicdata.com} \\
Dalian & CN & 146.0 & 2024 & \href{https://www.ceicdata.com/en/china/domestic-tourist-prefecture-level-city/cn-domestic-tourist-liaoning-dalian}{ceicdata.com} \\
Delhi & IN & 69.7 & 2025 & ceicdata.com (\href{https://www.ceicdata.com/en/india/domestic-tourist-visits-by-states}{1}, \href{https://www.ceicdata.com/en/india/foreign-tourist-visits-by-states}{2}) \\
Dongguan & CN & 27.6 & 2024 & \href{https://www.ceicdata.com/en/china/domestic-tourist-prefecture-level-city/cn-domestic-tourist-guangdong-dongguan}{ceicdata.com} \\
Guangzhou & CN & 260.0 & 2025 & \href{https://news.dayoo.com/guangzhou/202601/27/139995_54921538.htm}{dayoo.com} \\
Hangzhou & CN & 236.0 & 2025 & \href{https://hznews.hangzhou.com.cn/wenti/content/2026-04/21/content_9209350.htm}{hangzhou.com.cn}, \href{https://tidenews.com.cn/news.html?id=3383079}{tidenews.com.cn} \\
Hanoi & VN & 33.7 & 2025 & \href{https://en.vietnamplus.vn/hanoi-welcomes-more-than-337-million-visitors-in-2025-post334955.vnp}{vietnamplus.vn} \\
Harbin & CN & 179.1 & 2024 & \href{https://www.ceicdata.com/en/china/domestic-tourist-prefecture-level-city/cn-domestic-tourist-heilongjiang-harbin}{ceicdata.com}, \href{https://www.news.cn/local/20250303/017982353cf344c2a6f022e1705bae8f/c.html}{news.cn} \\
Hefei & CN & 145.5 & 2024 & \href{https://www.ceicdata.com/en/china/domestic-tourist-prefecture-level-city/cn-domestic-tourist-anhui-hefei}{ceicdata.com}, \href{https://finance.sina.com.cn/jjxw/2025-03-31/doc-inerpcsy1403997.shtml}{sina.com.cn} \\
Ho Chi Minh City & VN & 44.1 & 2024 & \href{https://b-company.jp/vietnam-tourism-in-2024-and-outlooks-for-2025/}{b-company.jp} \\
Hong Kong & HK & 49.9 & 2025 & \href{https://news.rthk.hk/rthk/en/component/k2/1840524-20260119.htm}{rthk.hk}, \href{https://www.thestandard.com.hk/news/article/322003/Hong-Kong-visitor-arrivals-climbed-12pc-to-499mn-in-2025}{thestandard.com.hk} \\
Istanbul & TR & 19.0 & 2025 & \href{https://hurriyetdailynews.com/turkiyes-2025-tourism-income-up-6-8-percent-to-65-2-billion-218417}{hurriyetdailynews.com} \\
Jakarta & ID & 2.0 & 2023 & \href{https://ekonomi.republika.co.id/berita/s8dxia502/bps-tren-turis-mancanegara-ke-jakarta-meningkat-pada-2023}{republika.co.id} \\
Kuala Lumpur & MY & 44.5 & 2024 & \href{https://www.dosm.gov.my/portal-main/release-content/domestic-tourism-survey-2024}{dosm.gov.my}, \href{https://www.travelandtourworld.com/news/article/kuala-lumpur-ranks-10th-globally-for-international-arrivals-in-2024-surging-malaysias-tourism-growth-and-global-appeal/}{travelandtourworld.com} \\
Nagoya & JP & 38.0 & 2025 & city.nagoya.jp (\href{https://www.city.nagoya.jp/shisei/toukei/1004251/1052133.html}{1}, \href{https://www.city.nagoya.jp/houdou/3003942/3003949/3005340.html}{2}) \\
Nanjing & CN & 180.8 & 2024 & \href{https://www.ceicdata.com/en/china/domestic-tourist-prefecture-level-city/cn-domestic-tourist-jiangsu-nanjing}{ceicdata.com} \\
Puyang & CN & 34.6 & 2024 & \href{https://pystj.puyang.gov.cn/content/2025/358101.html}{puyang.gov.cn} \\
Qingdao & CN & 140.0 & 2024 & \href{https://qingdao.dzwww.com/qingdaonews/202412/t20241209_15225995.htm}{dzwww.com} \\
Seoul & KR & 13.1 & 2024 & \href{https://mediahub.seoul.go.kr/archives/2013686}{seoul.go.kr} \\
Shanghai & CN & 425.0 & 2025 & \href{https://finance.eastmoney.com/a/202610133894109969.html}{eastmoney.com}, \href{https://m.thepaper.cn/newsDetail_forward_32466295}{thepaper.cn} \\
Shenyang & CN & 230.0 & 2025 & \href{https://www.nbd.com.cn/articles/2026-06-15/4427267.html}{nbd.com.cn} \\
Shenzhen & CN & 185.0 & 2024 & \href{https://www.eyeshenzhen.com/content/2025-01/17/content_31441748.htm}{eyeshenzhen.com}, \href{https://www.ctaweb.org.cn/en/xsjl/10129.html}{ctaweb.org.cn} \\
Singapore & SG & 16.9 & 2025 & \href{https://www.stb.gov.sg/about-stb/media-publications/media-centre/record-singapore-tourism-receipts-from-january-to-september-2025/}{stb.gov.sg} \\
Suzhou & CN & 200.0 & 2025 & \href{https://tjj.suzhou.gov.cn/sztjj/tjgb/202604/3dc4b574cabd4e86b36ec5d3280e927c.shtml}{suzhou.gov.cn} \\
Taipei & TW & 6.7 & 2024 & \href{https://admin.taiwan.net.tw/fapi/AttFile?type=AttFile&id=38412}{taiwan.net.tw}, \href{https://www.gvm.com.tw/article/119666}{gvm.com.tw} \\
Tehran & IR & 1.6 & 2016 & \href{https://www.eghtesadonline.com/\%D8\%A8\%D8\%AE\%D8\%B4-\%DA\%AF\%D8\%B1\%D8\%AF\%D8\%B4\%DA\%AF\%D8\%B1\%DB\%8C-87/227181-\%D8\%AA\%D9\%87\%D8\%B1\%D8\%A7\%D9\%86-\%D9\%85\%DB\%8C\%D8\%B2\%D8\%A8\%D8\%A7\%D9\%86-\%D9\%85\%DB\%8C\%D9\%84\%DB\%8C\%D9\%88\%D9\%86-\%DA\%AF\%D8\%B1\%D8\%AF\%D8\%B4\%DA\%AF\%D8\%B1-\%D8\%AE\%D8\%A7\%D8\%B1\%D8\%AC\%DB\%8C}{eghtesadonline.com} \\
Tianjin & CN & 261.4 & 2024 & \href{https://www.ceicdata.com/en/china/domestic-tourist-prefecture-level-city/cn-domestic-tourist-tianjin}{ceicdata.com}, \href{https://en.caapa.org/News_detial/1929795858184159232.html}{caapa.org} \\
Tokyo & JP & 508.6 & 2025 & \href{https://www.metro.tokyo.lg.jp/information/press/2026/06/2026063001}{tokyo.lg.jp} \\
Wuhan & CN & 360.0 & 2024 & \href{https://www.wuhan.gov.cn/ztzl/24zt/jsgjxfzxcs/gzcg/202512/t20251231_2705177.shtml}{wuhan.gov.cn} \\
Xi'an & CN & 327.0 & 2025 & \href{https://www.news.cn/photo/20261109/bdcb7f83f9844924af0596051cde0e53/c.html}{news.cn} \\
Yokohama & JP & 39.1 & 2025 & \href{https://www.city.yokohama.lg.jp/city-info/koho-kocho/press/bunka/2026/0618doutai.files/0003_20260618.pdf}{yokohama.lg.jp} \\
\bottomrule
\end{tabular}
\end{table}

%% file: acmmanuscript.bbl

\begin{thebibliography}{57}


\ifx \showCODEN    \undefined \def \showCODEN     #1{\unskip}     \fi
\ifx \showISBNx    \undefined \def \showISBNx     #1{\unskip}     \fi
\ifx \showISBNxiii \undefined \def \showISBNxiii  #1{\unskip}     \fi
\ifx \showISSN     \undefined \def \showISSN      #1{\unskip}     \fi
\ifx \showLCCN     \undefined \def \showLCCN      #1{\unskip}     \fi
\ifx \shownote     \undefined \def \shownote      #1{#1}          \fi
\ifx \showarticletitle \undefined \def \showarticletitle #1{#1}   \fi
\ifx \showURL      \undefined \def \showURL       {\relax}        \fi
\providecommand\bibfield[2]{#2}
\providecommand\bibinfo[2]{#2}
\providecommand\natexlab[1]{#1}
\providecommand\showeprint[2][]{arXiv:#2}
\makeatletter
\@ifundefined{NAT@parse@date}{}{\let\NAT@parse@date@orig\NAT@parse@date}
\@ifundefined{NAT@parse@date}{}{\def\NAT@parse@date#1#2#3#4#5#6@@{\NAT@parse@date@orig#1#2#3#4#5#6@@\def\NAT@tempyear{0000}\def\NAT@tempexlab{{?}}\ifx\NAT@year\NAT@tempyear\ifx\NAT@exlab\NAT@tempexlab\def\NAT@date{[n.\,d.]}\else\edef\NAT@date{[n.\,d.]\NAT@exlab}\fi\fi}}
\makeatother

\bibitem[Abdollahpouri et~al\mbox{.}(2019)]%
        {DBLP:conf/flairs/AbdollahpouriBM19}
\bibfield{author}{\bibinfo{person}{Himan Abdollahpouri}, \bibinfo{person}{Robin
  Burke}, {and} \bibinfo{person}{Bamshad Mobasher}.}
  \bibinfo{year}{2019}\natexlab{}.
\newblock \showarticletitle{Managing Popularity Bias in Recommender Systems
  with Personalized Re-Ranking}. In \bibinfo{booktitle}{\emph{FLAIRS}}.
  \bibinfo{publisher}{{AAAI}}, \bibinfo{pages}{413--418}.
\newblock


\bibitem[Barrena{-}Herr{\'{a}}n et~al\mbox{.}(2025)]%
        {DBLP:journals/ijgi/BarrenaHerranMG25a}
\bibfield{author}{\bibinfo{person}{Mikel Barrena{-}Herr{\'{a}}n},
  \bibinfo{person}{Itziar Modrego{-}Monforte}, {and} \bibinfo{person}{Olatz
  Grijalba}.} \bibinfo{year}{2025}\natexlab{}.
\newblock \showarticletitle{Mapping the Spatiotemporal Urban Footprint of
  Residents and Tourists: {A} Data-Driven Approach Based on User-Generated
  Reviews}.
\newblock \bibinfo{journal}{\emph{ISPRS International Journal of
  Geo-Information}} \bibinfo{volume}{14}, \bibinfo{number}{12}
  (\bibinfo{year}{2025}), \bibinfo{pages}{456}.
\newblock
\href{https://doi.org/10.3390/ijgi14120456}{doi:\nolinkurl{10.3390/ijgi14120456}}


\bibitem[Bauer et~al\mbox{.}(2024)]%
        {Bauer2024}
\bibfield{author}{\bibinfo{person}{Christine Bauer}, \bibinfo{person}{Eva
  Zangerle}, {and} \bibinfo{person}{Alan Said}.}
  \bibinfo{year}{2024}\natexlab{}.
\newblock \showarticletitle{Exploring the Landscape of Recommender Systems
  Evaluation: Practices and Perspectives}.
\newblock \bibinfo{journal}{\emph{ACM Transactions on Recommender Systems}}
  \bibinfo{volume}{2}, \bibinfo{number}{1}, Article \bibinfo{articleno}{11}
  (\bibinfo{date}{March} \bibinfo{year}{2024}), \bibinfo{numpages}{31}~pages.
\newblock
\href{https://doi.org/10.1145/3629170}{doi:\nolinkurl{10.1145/3629170}}


\bibitem[Bellog{\'i}n et~al\mbox{.}(2026a)]%
        {BelloginDietzRicciSanchez2026TTRS}
\bibfield{author}{\bibinfo{person}{Alejandro Bellog{\'i}n},
  \bibinfo{person}{Linus~W. Dietz}, \bibinfo{person}{Francesco Ricci}, {and}
  \bibinfo{person}{Pablo S{\'a}nchez}.} \bibinfo{year}{2026}\natexlab{a}.
\newblock \bibinfo{title}{Behavior-Mining, Generative Conversations, and
  Collaborative Advisory: The Future of Travel and Tourism Recommender
  Systems}.
\newblock \bibinfo{howpublished}{arXiv:2610.08232}.
\newblock
\href{https://doi.org/10.48550/arxiv.2610.08232}{doi:\nolinkurl{10.48550/arxiv.2610.08232}}


\bibitem[Bellog{\'i}n et~al\mbox{.}(2026b)]%
        {BelloginDietzRicciSanchez2026}
\bibfield{author}{\bibinfo{person}{Alejandro Bellog{\'i}n},
  \bibinfo{person}{Linus~W. Dietz}, \bibinfo{person}{Francesco Ricci}, {and}
  \bibinfo{person}{Pablo S{\'a}nchez}.} \bibinfo{year}{2026}\natexlab{b}.
\newblock \showarticletitle{Point of Interest Recommendation: Pitfalls and
  Research Directions}.
\newblock \bibinfo{journal}{\emph{ACM Transactions on Recommender Systems}}
  (\bibinfo{date}{May} \bibinfo{year}{2026}).
\newblock
\showISSN{2770-6699}
\href{https://doi.org/10.1145/3816430}{doi:\nolinkurl{10.1145/3816430}}


\bibitem[Bothorel et~al\mbox{.}(2018)]%
        {DBLP:series/lncs/BothorelLPN18}
\bibfield{author}{\bibinfo{person}{C{\'{e}}cile Bothorel},
  \bibinfo{person}{Neal Lathia}, \bibinfo{person}{Romain
  Picot{-}Cl{\'{e}}mente}, {and} \bibinfo{person}{Anastasios Noulas}.}
  \bibinfo{year}{2018}\natexlab{}.
\newblock \showarticletitle{Location Recommendation with Social Media Data}.
\newblock In \bibinfo{booktitle}{\emph{Social Information Access - Systems and
  Technologies}}, \bibfield{editor}{\bibinfo{person}{Peter Brusilovsky} {and}
  \bibinfo{person}{Daqing He}} (Eds.). \bibinfo{series}{LNCS},
  Vol.~\bibinfo{volume}{10100}. \bibinfo{publisher}{Springer},
  \bibinfo{pages}{624--653}.
\newblock
\href{https://doi.org/10.1007/978-3-319-90092-6_16}{doi:\nolinkurl{10.1007/978-3-319-90092-6_16}}


\bibitem[Cho et~al\mbox{.}(2011)]%
        {DBLP:conf/kdd/ChoML11}
\bibfield{author}{\bibinfo{person}{Eunjoon Cho}, \bibinfo{person}{Seth~A.
  Myers}, {and} \bibinfo{person}{Jure Leskovec}.}
  \bibinfo{year}{2011}\natexlab{}.
\newblock \showarticletitle{Friendship and mobility: user movement in
  location-based social networks}. In \bibinfo{booktitle}{\emph{17th ACM SIGKDD
  International Conference on Knowledge Discovery and Data Mining}}.
  \bibinfo{publisher}{{ACM}}, \bibinfo{pages}{1082--1090}.
\newblock
\href{https://doi.org/10.1145/2020408.2020579}{doi:\nolinkurl{10.1145/2020408.2020579}}


\bibitem[Choudhury et~al\mbox{.}(2010)]%
        {DBLP:conf/ht/ChoudhuryFAGLY10}
\bibfield{author}{\bibinfo{person}{Munmun~De Choudhury}, \bibinfo{person}{Moran
  Feldman}, \bibinfo{person}{Sihem Amer{-}Yahia}, \bibinfo{person}{Nadav
  Golbandi}, \bibinfo{person}{Ronny Lempel}, {and} \bibinfo{person}{Cong Yu}.}
  \bibinfo{year}{2010}\natexlab{}.
\newblock \showarticletitle{Automatic construction of travel itineraries using
  social breadcrumbs}. In \bibinfo{booktitle}{\emph{21st ACM Conference on
  Hypertext and Hypermedia}}. \bibinfo{publisher}{{ACM}},
  \bibinfo{pages}{35--44}.
\newblock
\href{https://doi.org/10.1145/1810617.1810626}{doi:\nolinkurl{10.1145/1810617.1810626}}


\bibitem[Colburn(2010)]%
        {MacworldGowalla2010}
\bibfield{author}{\bibinfo{person}{Beau Colburn}.}
  \bibinfo{year}{2010}\natexlab{}.
\newblock \bibinfo{title}{Gowalla for {iPhone}}.
\newblock \bibinfo{howpublished}{{Macworld}.
  \url{https://www.macworld.com/article/202164/gowalla.html}}.
\newblock
\newblock
\shownote{Accessed: 4 August 2026}.


\bibitem[Derdouri and Osaragi(2021)]%
        {ica-proc-4-26-2021}
\bibfield{author}{\bibinfo{person}{A. Derdouri} {and} \bibinfo{person}{T.
  Osaragi}.} \bibinfo{year}{2021}\natexlab{}.
\newblock \showarticletitle{Exploring the Differences Between Tourists and
  Locals in Urban Settings Through Multi-labeled Geotagged Photos: The Case of
  Tokyo}.
\newblock \bibinfo{journal}{\emph{Proceedings of the ICA}}  \bibinfo{volume}{4}
  (\bibinfo{year}{2021}), \bibinfo{pages}{26}.
\newblock
\href{https://doi.org/10.5194/ica-proc-4-26-2021}{doi:\nolinkurl{10.5194/ica-proc-4-26-2021}}


\bibitem[Dietz et~al\mbox{.}(2020)]%
        {Dietz2020}
\bibfield{author}{\bibinfo{person}{Linus~W. Dietz}, \bibinfo{person}{Avradip
  Sen}, \bibinfo{person}{Rinita Roy}, {and} \bibinfo{person}{Wolfgang
  W\"orndl}.} \bibinfo{year}{2020}\natexlab{}.
\newblock \showarticletitle{Mining Trips from Location-based Social Networks
  for Clustering Travelers and Destinations}.
\newblock \bibinfo{journal}{\emph{Information Technology \& Tourism}}
  \bibinfo{volume}{22}, \bibinfo{number}{1} (\bibinfo{date}{March}
  \bibinfo{year}{2020}), \bibinfo{pages}{131--166}.
\newblock
\showISSN{1098-3058}
\href{https://doi.org/10.1007/s40558-020-00170-6}{doi:\nolinkurl{10.1007/s40558-020-00170-6}}


\bibitem[Dietz et~al\mbox{.}(2025)]%
        {Dietz2025Understanding}
\bibfield{author}{\bibinfo{person}{Linus~W. Dietz}, \bibinfo{person}{Pablo
  Sánchez}, {and} \bibinfo{person}{Alejandro Bellogín}.}
  \bibinfo{year}{2025}\natexlab{}.
\newblock \showarticletitle{Understanding the Influence of Data Characteristics
  on the Performance of Point-of-Interest Recommendation Algorithms}.
\newblock \bibinfo{journal}{\emph{Information Technology \& Tourism}}
  \bibinfo{volume}{27}, \bibinfo{number}{1} (\bibinfo{date}{Jan.}
  \bibinfo{year}{2025}), \bibinfo{pages}{75--124}.
\newblock
\showISSN{1943-4294}
\href{https://doi.org/10.1007/s40558-024-00304-0}{doi:\nolinkurl{10.1007/s40558-024-00304-0}}


\bibitem[Dietz et~al\mbox{.}(2024)]%
        {Dietz_2024}
\bibfield{author}{\bibinfo{person}{Linus~W. Dietz}, \bibinfo{person}{Sanja
  \v{S}\'{c}epanovi\'{c}}, \bibinfo{person}{Ke Zhou}, {and}
  \bibinfo{person}{Daniele Quercia}.} \bibinfo{year}{2024}\natexlab{}.
\newblock \showarticletitle{Exploratory Analysis of Recommending Urban Parks
  for Health-Promoting Activities}. In \bibinfo{booktitle}{\emph{18th ACM
  Conference on Recommender Systems}} \emph{(\bibinfo{series}{{RecSys'24}})}.
  \bibinfo{publisher}{{ACM}}, \bibinfo{pages}{1131--1135}.
\newblock
\href{https://doi.org/10.1145/3640457.3691712}{doi:\nolinkurl{10.1145/3640457.3691712}}


\bibitem[Dong et~al\mbox{.}(2024)]%
        {Dong2024Defining}
\bibfield{author}{\bibinfo{person}{Lei Dong}, \bibinfo{person}{Fabio Duarte},
  \bibinfo{person}{Gilles Duranton}, \bibinfo{person}{Paolo Santi},
  \bibinfo{person}{Marc Barthelemy}, \bibinfo{person}{Michael Batty},
  \bibinfo{person}{Luís Bettencourt}, \bibinfo{person}{Michael Goodchild},
  \bibinfo{person}{Gary Hack}, \bibinfo{person}{Yu Liu},
  \bibinfo{person}{Denise Pumain}, \bibinfo{person}{Wenzhong Shi},
  \bibinfo{person}{Vincent Verbavatz}, \bibinfo{person}{Geoffrey~B. West},
  \bibinfo{person}{Anthony G.~O. Yeh}, {and} \bibinfo{person}{Carlo Ratti}.}
  \bibinfo{year}{2024}\natexlab{}.
\newblock \showarticletitle{Defining a city — delineating urban areas using
  cell-phone data}.
\newblock \bibinfo{journal}{\emph{Nature Cities}} \bibinfo{volume}{1},
  \bibinfo{number}{2} (\bibinfo{date}{Jan.} \bibinfo{year}{2024}),
  \bibinfo{pages}{117--125}.
\newblock
\showISSN{2731-9997}
\href{https://doi.org/10.1038/s44284-023-00019-z}{doi:\nolinkurl{10.1038/s44284-023-00019-z}}


\bibitem[Faraji et~al\mbox{.}(2023)]%
        {DBLP:conf/gis/FarajiLAAYNP23}
\bibfield{author}{\bibinfo{person}{Ali Faraji}, \bibinfo{person}{Jing Li},
  \bibinfo{person}{Gian Alix}, \bibinfo{person}{Mahmoud Alsaeed},
  \bibinfo{person}{Nina Yanin}, \bibinfo{person}{Amirhossein Nadiri}, {and}
  \bibinfo{person}{Manos Papagelis}.} \bibinfo{year}{2023}\natexlab{}.
\newblock \showarticletitle{Point2Hex: Higher-order Mobility Flow Data and
  Resources}. In \bibinfo{booktitle}{\emph{31st {ACM} International Conference
  on Advances in Geographic Information Systems}},
  \bibfield{editor}{\bibinfo{person}{Matthias Renz} {and}
  \bibinfo{person}{Mario~A. Nascimento}} (Eds.). \bibinfo{publisher}{{ACM}},
  \bibinfo{pages}{69:1--69:4}.
\newblock
\href{https://doi.org/10.1145/3589132.3625619}{doi:\nolinkurl{10.1145/3589132.3625619}}


\bibitem[Ferreira et~al\mbox{.}(2020)]%
        {DBLP:journals/comcom/FerreiraSL20}
\bibfield{author}{\bibinfo{person}{Ana Paula~Gomes Ferreira},
  \bibinfo{person}{Thiago~Henrique Silva}, {and} \bibinfo{person}{Antonio A.~F.
  Loureiro}.} \bibinfo{year}{2020}\natexlab{}.
\newblock \showarticletitle{Uncovering spatiotemporal and semantic aspects of
  tourists mobility using social sensing}.
\newblock \bibinfo{journal}{\emph{Computer Communications}}
  \bibinfo{volume}{160} (\bibinfo{year}{2020}), \bibinfo{pages}{240--252}.
\newblock
\href{https://doi.org/10.1016/j.comcom.2020.06.005}{doi:\nolinkurl{10.1016/j.comcom.2020.06.005}}


\bibitem[Fischer(2010)]%
        {Fischer2010LocalsTourists}
\bibfield{author}{\bibinfo{person}{Erica Fischer}.}
  \bibinfo{year}{2010}\natexlab{}.
\newblock \bibinfo{title}{Locals and Tourists}.
\newblock \bibinfo{howpublished}{Flickr album}.
\newblock
\urldef\tempurl%
\url{https://www.flickr.com/photos/walkingsf/albums/72157624209158632/}
\showURL{%
\tempurl}


\bibitem[{Foursquare}(nd)]%
        {FoursquareHistory}
\bibfield{author}{\bibinfo{person}{{Foursquare}}.}
  \bibinfo{year}{n.d.}\natexlab{}.
\newblock \bibinfo{title}{Who We Are: How We Got Here}.
\newblock \bibinfo{howpublished}{Foursquare.
  \url{https://foursquare.com/company/who-we-are/}}.
\newblock
\newblock
\shownote{Accessed: 4 August 2026}.


\bibitem[{GeoNames}(2026)]%
        {geonames_cities15000}
\bibfield{author}{\bibinfo{person}{{GeoNames}}.}
  \bibinfo{year}{2026}\natexlab{}.
\newblock \bibinfo{title}{{GeoNames} Gazetteer}.
\newblock
\urldef\tempurl%
\url{https://download.geonames.org/export/dump/cities15000.zip}
\showURL{%
\tempurl}
\newblock
\shownote{Accessed 2026-09-09}.


\bibitem[Gilbertson(2008)]%
        {WiredBrightkite2008}
\bibfield{author}{\bibinfo{person}{Scott Gilbertson}.}
  \bibinfo{year}{2008}\natexlab{}.
\newblock \bibinfo{title}{Brightkite Goes Public: Find Out What's Happening
  Near You}.
\newblock \bibinfo{howpublished}{{WIRED}.
  \url{https://www.wired.com/2008/12/brightkite-goes/}}.
\newblock
\newblock
\shownote{Accessed: 4 August 2026}.


\bibitem[Girardin et~al\mbox{.}(2008)]%
        {Girardin01032008}
\bibfield{author}{\bibinfo{person}{Fabien Girardin},
  \bibinfo{person}{Filippo~Dal Fiore}, \bibinfo{person}{Carlo Ratti}, {and}
  \bibinfo{person}{Josep Blat}.} \bibinfo{year}{2008}\natexlab{}.
\newblock \showarticletitle{Leveraging explicitly disclosed location
  information to understand tourist dynamics}.
\newblock \bibinfo{journal}{\emph{Journal of Location Based Services}}
  \bibinfo{volume}{2}, \bibinfo{number}{1} (\bibinfo{year}{2008}),
  \bibinfo{pages}{41--56}.
\newblock
\href{https://doi.org/10.1080/17489720802261138}{doi:\nolinkurl{10.1080/17489720802261138}}


\bibitem[Gupta and Bedathur(2022)]%
        {Gupta2022}
\bibfield{author}{\bibinfo{person}{Vinayak Gupta} {and}
  \bibinfo{person}{Srikanta Bedathur}.} \bibinfo{year}{2022}\natexlab{}.
\newblock \showarticletitle{Doing More with Less: Overcoming Data Scarcity for
  {POI} Recommendation via Cross-Region Transfer}.
\newblock \bibinfo{journal}{\emph{ACM Transactions on Intelligent Systems and
  Technology}} \bibinfo{volume}{13}, \bibinfo{number}{3}, Article
  \bibinfo{articleno}{50} (\bibinfo{date}{April} \bibinfo{year}{2022}),
  \bibinfo{numpages}{24}~pages.
\newblock
\showISSN{2157-6904}
\href{https://doi.org/10.1145/3511711}{doi:\nolinkurl{10.1145/3511711}}


\bibitem[Gusak and Frolov(2026)]%
        {10.1145/3773078.3841280}
\bibfield{author}{\bibinfo{person}{Danil Gusak} {and} \bibinfo{person}{Evgeny
  Frolov}.} \bibinfo{year}{2026}\natexlab{}.
\newblock \showarticletitle{Your 5-Core Train Split May Not Be 5-Core: Core
  Filtering and Temporal Splitting Do Not Commute}. In
  \bibinfo{booktitle}{\emph{20th ACM Conference on Recommender Systems}}
  \emph{(\bibinfo{series}{{RecSys'26}})}. \bibinfo{publisher}{{ACM}},
  \bibinfo{address}{New York, NY, USA}, \bibinfo{pages}{1786--1789}.
\newblock
\showISBNx{9798400722844}
\href{https://doi.org/10.1145/3773078.3841280}{doi:\nolinkurl{10.1145/3773078.3841280}}


\bibitem[Hajisafi et~al\mbox{.}(2023)]%
        {DBLP:conf/gis/HajisafiLSHSCS23}
\bibfield{author}{\bibinfo{person}{Arash Hajisafi}, \bibinfo{person}{Haowen
  Lin}, \bibinfo{person}{Sina Shaham}, \bibinfo{person}{Haoji Hu},
  \bibinfo{person}{Maria~Despoina Siampou}, \bibinfo{person}{Yao{-}Yi Chiang},
  {and} \bibinfo{person}{Cyrus Shahabi}.} \bibinfo{year}{2023}\natexlab{}.
\newblock \showarticletitle{Learning Dynamic Graphs from All Contextual
  Information for Accurate Point-of-Interest Visit Forecasting}. In
  \bibinfo{booktitle}{\emph{31st {ACM} International Conference on Advances in
  Geographic Information Systems}}, \bibfield{editor}{\bibinfo{person}{Matthias
  Renz} {and} \bibinfo{person}{Mario~A. Nascimento}} (Eds.).
  \bibinfo{publisher}{{ACM}}, \bibinfo{pages}{22:1--22:12}.
\newblock
\href{https://doi.org/10.1145/3589132.3625567}{doi:\nolinkurl{10.1145/3589132.3625567}}


\bibitem[Harper and Konstan(2015)]%
        {Harper2015}
\bibfield{author}{\bibinfo{person}{F.~Maxwell Harper} {and}
  \bibinfo{person}{Joseph~A. Konstan}.} \bibinfo{year}{2015}\natexlab{}.
\newblock \showarticletitle{The MovieLens Datasets: History and Context}.
\newblock \bibinfo{journal}{\emph{ACM Transactions on Interactive Intelligent
  Systems}} \bibinfo{volume}{5}, \bibinfo{number}{4}, Article
  \bibinfo{articleno}{19} (\bibinfo{date}{Dec.} \bibinfo{year}{2015}),
  \bibinfo{numpages}{19}~pages.
\newblock
\showISSN{2160-6455}
\href{https://doi.org/10.1145/2827872}{doi:\nolinkurl{10.1145/2827872}}


\bibitem[Hauff(2013)]%
        {DBLP:conf/sigir/Hauff13}
\bibfield{author}{\bibinfo{person}{Claudia Hauff}.}
  \bibinfo{year}{2013}\natexlab{}.
\newblock \showarticletitle{A study on the accuracy of Flickr's geotag data}.
  In \bibinfo{booktitle}{\emph{36th International {ACM} {SIGIR} Conference on
  Research and Development in Information Retrieval}},
  \bibfield{editor}{\bibinfo{person}{Gareth J.~F. Jones},
  \bibinfo{person}{Paraic Sheridan}, \bibinfo{person}{Diane Kelly},
  \bibinfo{person}{Maarten de~Rijke}, {and} \bibinfo{person}{Tetsuya Sakai}}
  (Eds.). \bibinfo{publisher}{{ACM}}, \bibinfo{pages}{1037--1040}.
\newblock
\href{https://doi.org/10.1145/2484028.2484154}{doi:\nolinkurl{10.1145/2484028.2484154}}


\bibitem[Herzog et~al\mbox{.}(2019)]%
        {Herzog2019}
\bibfield{author}{\bibinfo{person}{Daniel Herzog}, \bibinfo{person}{Linus~W.
  Dietz}, {and} \bibinfo{person}{Wolfgang W\"orndl}.}
  \bibinfo{year}{2019}\natexlab{}.
\newblock \showarticletitle{Tourist Trip Recommendations -- Foundations, State
  of the Art and Challenges}.
\newblock In \bibinfo{booktitle}{\emph{Personalized Human-Computer
  Interaction}}, \bibfield{editor}{\bibinfo{person}{Miriam Augstein},
  \bibinfo{person}{Eelco Herder}, {and} \bibinfo{person}{Wolfgang W\"orndl}}
  (Eds.). \bibinfo{publisher}{de Gruyter Oldenbourg}, \bibinfo{address}{Berlin,
  Germany}, \bibinfo{pages}{159--182}.
\newblock
\showISBNx{978-3-11-055247-8}
\href{https://doi.org/10.1515/9783110552485-006}{doi:\nolinkurl{10.1515/9783110552485-006}}


\bibitem[Jeffries(2011)]%
        {Jeffries2011Foursquare}
\bibfield{author}{\bibinfo{person}{Adrianne Jeffries}.}
  \bibinfo{year}{2011}\natexlab{}.
\newblock \bibinfo{title}{{Foursquare} 3.0 Adds Recommendations and Search}.
\newblock \bibinfo{howpublished}{{Observer}.
  \url{https://observer.com/2011/03/foursquare-30-adds-recommendations-and-search/}}.
\newblock
\newblock
\shownote{Published: 8 March 2011; accessed: 4 August 2026}.


\bibitem[Kariryaa et~al\mbox{.}(2018)]%
        {Kariryaa2018}
\bibfield{author}{\bibinfo{person}{Ankit Kariryaa}, \bibinfo{person}{Isaac
  Johnson}, \bibinfo{person}{Johannes Sch{\"o}ning}, {and}
  \bibinfo{person}{Brent Hecht}.} \bibinfo{year}{2018}\natexlab{}.
\newblock \showarticletitle{Defining and Predicting the Localness of
  Volunteered Geographic Information using Ground Truth Data}. In
  \bibinfo{booktitle}{\emph{2018 CHI Conference on Human Factors in Computing
  Systems}} \emph{(\bibinfo{series}{{CHI'18}})}. \bibinfo{publisher}{{ACM}},
  \bibinfo{pages}{1--12}.
\newblock
\showISBNx{9781450356206}
\href{https://doi.org/10.1145/3173574.3173839}{doi:\nolinkurl{10.1145/3173574.3173839}}


\bibitem[Li et~al\mbox{.}(2022)]%
        {DBLP:conf/acl/LiSM22}
\bibfield{author}{\bibinfo{person}{Jiacheng Li}, \bibinfo{person}{Jingbo
  Shang}, {and} \bibinfo{person}{Julian~J. McAuley}.}
  \bibinfo{year}{2022}\natexlab{}.
\newblock \showarticletitle{UCTopic: Unsupervised Contrastive Learning for
  Phrase Representations and Topic Mining}. In \bibinfo{booktitle}{\emph{60th
  Annual Meeting of the Association for Computational Linguistics}}.
  \bibinfo{pages}{6159--6169}.
\newblock
\href{https://doi.org/10.18653/v1/2022.acl-long.426}{doi:\nolinkurl{10.18653/v1/2022.acl-long.426}}


\bibitem[Lindqvist et~al\mbox{.}(2011)]%
        {DBLP:conf/chi/LindqvistCWHZ11}
\bibfield{author}{\bibinfo{person}{Janne Lindqvist}, \bibinfo{person}{Justin
  Cranshaw}, \bibinfo{person}{Jason Wiese}, \bibinfo{person}{Jason~I. Hong},
  {and} \bibinfo{person}{John Zimmerman}.} \bibinfo{year}{2011}\natexlab{}.
\newblock \showarticletitle{I'm the mayor of my house: examining why people use
  foursquare - a social-driven location sharing application}. In
  \bibinfo{booktitle}{\emph{SIGCHI Conference on Human Factors in Computing
  Systems}}. \bibinfo{publisher}{{ACM}}, \bibinfo{pages}{2409--2418}.
\newblock
\href{https://doi.org/10.1145/1978942.1979295}{doi:\nolinkurl{10.1145/1978942.1979295}}


\bibitem[Linxen et~al\mbox{.}(2021)]%
        {Linxen2021}
\bibfield{author}{\bibinfo{person}{Sebastian Linxen},
  \bibinfo{person}{Christian Sturm}, \bibinfo{person}{Florian Br{\"u}hlmann},
  \bibinfo{person}{Vincent Cassau}, \bibinfo{person}{Klaus Opwis}, {and}
  \bibinfo{person}{Katharina Reinecke}.} \bibinfo{year}{2021}\natexlab{}.
\newblock \showarticletitle{How {WEIRD} is {CHI?}}. In
  \bibinfo{booktitle}{\emph{2021 CHI Conference on Human Factors in Computing
  Systems}} \emph{(\bibinfo{series}{{CHI'21}})}. \bibinfo{publisher}{{ACM}},
  Article \bibinfo{articleno}{143}, \bibinfo{numpages}{14}~pages.
\newblock
\showISBNx{9781450380966}
\href{https://doi.org/10.1145/3411764.3445488}{doi:\nolinkurl{10.1145/3411764.3445488}}


\bibitem[Liu et~al\mbox{.}(2016)]%
        {DBLP:conf/kdd/LiuLLQX16}
\bibfield{author}{\bibinfo{person}{Yanchi Liu}, \bibinfo{person}{Chuanren Liu},
  \bibinfo{person}{Bin Liu}, \bibinfo{person}{Meng Qu}, {and}
  \bibinfo{person}{Hui Xiong}.} \bibinfo{year}{2016}\natexlab{}.
\newblock \showarticletitle{Unified Point-of-Interest Recommendation with
  Temporal Interval Assessment}. In \bibinfo{booktitle}{\emph{22nd {ACM}
  {SIGKDD} International Conference on Knowledge Discovery and Data Mining}},
  \bibfield{editor}{\bibinfo{person}{Balaji Krishnapuram},
  \bibinfo{person}{Mohak Shah}, \bibinfo{person}{Alexander~J. Smola},
  \bibinfo{person}{Charu~C. Aggarwal}, \bibinfo{person}{Dou Shen}, {and}
  \bibinfo{person}{Rajeev Rastogi}} (Eds.). \bibinfo{publisher}{{ACM}},
  \bibinfo{pages}{1015--1024}.
\newblock
\href{https://doi.org/10.1145/2939672.2939773}{doi:\nolinkurl{10.1145/2939672.2939773}}


\bibitem[Manca et~al\mbox{.}(2017)]%
        {MANCA201756}
\bibfield{author}{\bibinfo{person}{Matteo Manca}, \bibinfo{person}{Ludovico
  Boratto}, \bibinfo{person}{Victor {Morell Roman}}, \bibinfo{person}{Oriol
  {Martori i Gallissà}}, {and} \bibinfo{person}{Andreas Kaltenbrunner}.}
  \bibinfo{year}{2017}\natexlab{}.
\newblock \showarticletitle{Using social media to characterize urban mobility
  patterns}.
\newblock \bibinfo{journal}{\emph{Online Social Networks and Media}}
  \bibinfo{volume}{1} (\bibinfo{year}{2017}), \bibinfo{pages}{56--69}.
\newblock
\showISSN{2468-6964}
\href{https://doi.org/10.1016/j.osnem.2017.04.002}{doi:\nolinkurl{10.1016/j.osnem.2017.04.002}}


\bibitem[Mansoury et~al\mbox{.}(2026)]%
        {10.1145/3841477}
\bibfield{author}{\bibinfo{person}{Masoud Mansoury}, \bibinfo{person}{Jin
  Huang}, \bibinfo{person}{Mykola Pechenizkiy}, \bibinfo{person}{Herke van
  Hoof}, {and} \bibinfo{person}{Maarten de Rijke}.}
  \bibinfo{year}{2026}\natexlab{}.
\newblock \showarticletitle{The Unfairness of Multifactorial Bias in
  Recommendation}.
\newblock \bibinfo{journal}{\emph{ACM Trans. Inf. Syst.}} \bibinfo{volume}{44},
  \bibinfo{number}{8}, Article \bibinfo{articleno}{172} (\bibinfo{date}{Oct.}
  \bibinfo{year}{2026}), \bibinfo{numpages}{32}~pages.
\newblock
\showISSN{1046-8188}
\href{https://doi.org/10.1145/3841477}{doi:\nolinkurl{10.1145/3841477}}


\bibitem[Qin et~al\mbox{.}(2024)]%
        {DBLP:journals/tois/QinWJLZ24}
\bibfield{author}{\bibinfo{person}{Yifang Qin}, \bibinfo{person}{Hongjun Wu},
  \bibinfo{person}{Wei Ju}, \bibinfo{person}{Xiao Luo}, {and}
  \bibinfo{person}{Ming Zhang}.} \bibinfo{year}{2024}\natexlab{}.
\newblock \showarticletitle{A Diffusion Model for {POI} Recommendation}.
\newblock \bibinfo{journal}{\emph{ACM Transactions on Information Systems}}
  \bibinfo{volume}{42}, \bibinfo{number}{2} (\bibinfo{year}{2024}),
  \bibinfo{pages}{54:1--54:27}.
\newblock
\href{https://doi.org/10.1145/3624475}{doi:\nolinkurl{10.1145/3624475}}


\bibitem[Rahmani et~al\mbox{.}(2022)]%
        {DBLP:journals/tois/RahmaniABC22}
\bibfield{author}{\bibinfo{person}{Hossein~A. Rahmani},
  \bibinfo{person}{Mohammad Aliannejadi}, \bibinfo{person}{Mitra Baratchi},
  {and} \bibinfo{person}{Fabio Crestani}.} \bibinfo{year}{2022}\natexlab{}.
\newblock \showarticletitle{A Systematic Analysis on the Impact of Contextual
  Information on Point-of-Interest Recommendation}.
\newblock \bibinfo{journal}{\emph{ACM Transactions on Information Systems}}
  \bibinfo{volume}{40}, \bibinfo{number}{4} (\bibinfo{year}{2022}),
  \bibinfo{pages}{88:1--88:35}.
\newblock
\href{https://doi.org/10.1145/3508478}{doi:\nolinkurl{10.1145/3508478}}


\bibitem[S{\'{a}}nchez and Bellog{\'{\i}}n(2021)]%
        {DBLP:journals/ipm/SanchezB21}
\bibfield{author}{\bibinfo{person}{Pablo S{\'{a}}nchez} {and}
  \bibinfo{person}{Alejandro Bellog{\'{\i}}n}.}
  \bibinfo{year}{2021}\natexlab{}.
\newblock \showarticletitle{On the effects of aggregation strategies for
  different groups of users in venue recommendation}.
\newblock \bibinfo{journal}{\emph{Information Processing \& Management}}
  \bibinfo{volume}{58}, \bibinfo{number}{5} (\bibinfo{year}{2021}),
  \bibinfo{pages}{102609}.
\newblock
\href{https://doi.org/10.1016/j.ipm.2021.102609}{doi:\nolinkurl{10.1016/j.ipm.2021.102609}}


\bibitem[S{\'{a}}nchez and Bellog{\'{\i}}n(2022)]%
        {DBLP:journals/csur/SanchezB22}
\bibfield{author}{\bibinfo{person}{Pablo S{\'{a}}nchez} {and}
  \bibinfo{person}{Alejandro Bellog{\'{\i}}n}.}
  \bibinfo{year}{2022}\natexlab{}.
\newblock \showarticletitle{Point-of-Interest Recommender Systems Based on
  Location-Based Social Networks: {A} Survey from an Experimental Perspective}.
\newblock \bibinfo{journal}{\emph{Comput. Surveys}} \bibinfo{volume}{54},
  \bibinfo{number}{11s} (\bibinfo{year}{2022}), \bibinfo{pages}{223:1--223:37}.
\newblock
\href{https://doi.org/10.1145/3510409}{doi:\nolinkurl{10.1145/3510409}}


\bibitem[S{\'{a}}nchez et~al\mbox{.}(2023)]%
        {DBLP:journals/datamine/SanchezBB23}
\bibfield{author}{\bibinfo{person}{Pablo S{\'{a}}nchez},
  \bibinfo{person}{Alejandro Bellog{\'{\i}}n}, {and} \bibinfo{person}{Ludovico
  Boratto}.} \bibinfo{year}{2023}\natexlab{}.
\newblock \showarticletitle{Bias characterization, assessment, and mitigation
  in location-based recommender systems}.
\newblock \bibinfo{journal}{\emph{Data Mining and Knowledge Discovery}}
  \bibinfo{volume}{37}, \bibinfo{number}{5} (\bibinfo{year}{2023}),
  \bibinfo{pages}{1885--1929}.
\newblock
\href{https://doi.org/10.1007/s10618-022-00913-5}{doi:\nolinkurl{10.1007/s10618-022-00913-5}}


\bibitem[S{\'{a}}nchez and Dietz(2022)]%
        {DBLP:conf/um/SanchezD22}
\bibfield{author}{\bibinfo{person}{Pablo S{\'{a}}nchez} {and}
  \bibinfo{person}{Linus~W. Dietz}.} \bibinfo{year}{2022}\natexlab{}.
\newblock \showarticletitle{Travelers vs. Locals: The Effect of Cluster
  Analysis in Point-of-Interest Recommendation}. In
  \bibinfo{booktitle}{\emph{30th ACM Conference on User Modeling, Adaptation
  and Personalization}}. \bibinfo{publisher}{{ACM}}, \bibinfo{pages}{132--142}.
\newblock
\href{https://doi.org/10.1145/3503252.3531320}{doi:\nolinkurl{10.1145/3503252.3531320}}


\bibitem[Shao et~al\mbox{.}(2025)]%
        {DBLP:conf/acl/ShaoW0025}
\bibfield{author}{\bibinfo{person}{Zijian Shao}, \bibinfo{person}{Jiancan Wu},
  \bibinfo{person}{Weijian Chen}, {and} \bibinfo{person}{Xiang Wang}.}
  \bibinfo{year}{2025}\natexlab{}.
\newblock \showarticletitle{Personal Travel Solver: {A} Preference-Driven
  LLM-Solver System for Travel Planning}. In \bibinfo{booktitle}{\emph{63rd
  Annual Meeting of the Association for Computational Linguistics}},
  \bibfield{editor}{\bibinfo{person}{Wanxiang Che}, \bibinfo{person}{Joyce
  Nabende}, \bibinfo{person}{Ekaterina Shutova}, {and}
  \bibinfo{person}{Mohammad~Taher Pilehvar}} (Eds.).
  \bibinfo{publisher}{{ACL}}, \bibinfo{pages}{27622--27642}.
\newblock
\href{https://doi.org/10.18653/v1/2025.acl-long.1339}{doi:\nolinkurl{10.18653/v1/2025.acl-long.1339}}


\bibitem[Thomee et~al\mbox{.}(2016)]%
        {DBLP:journals/cacm/ThomeeSFENPBL16}
\bibfield{author}{\bibinfo{person}{Bart Thomee}, \bibinfo{person}{David~A.
  Shamma}, \bibinfo{person}{Gerald Friedland}, \bibinfo{person}{Benjamin
  Elizalde}, \bibinfo{person}{Karl Ni}, \bibinfo{person}{Douglas Poland},
  \bibinfo{person}{Damian Borth}, {and} \bibinfo{person}{Li{-}Jia Li}.}
  \bibinfo{year}{2016}\natexlab{}.
\newblock \showarticletitle{{YFCC100M:} the new data in multimedia research}.
\newblock \bibinfo{journal}{\emph{Commun. ACM}} \bibinfo{volume}{59},
  \bibinfo{number}{2} (\bibinfo{year}{2016}), \bibinfo{pages}{64--73}.
\newblock
\href{https://doi.org/10.1145/2812802}{doi:\nolinkurl{10.1145/2812802}}


\bibitem[Vu et~al\mbox{.}(2021)]%
        {Vu03042021}
\bibfield{author}{\bibinfo{person}{Huy~Quan Vu}, \bibinfo{person}{Birgit
  Muskat}, \bibinfo{person}{Gang Li}, {and} \bibinfo{person}{Rob Law}.}
  \bibinfo{year}{2021}\natexlab{}.
\newblock \showarticletitle{Improving the resident–tourist relationship in
  urban hotspots}.
\newblock \bibinfo{journal}{\emph{Journal of Sustainable Tourism}}
  \bibinfo{volume}{29}, \bibinfo{number}{4} (\bibinfo{year}{2021}),
  \bibinfo{pages}{595--615}.
\newblock
\href{https://doi.org/10.1080/09669582.2020.1818087}{doi:\nolinkurl{10.1080/09669582.2020.1818087}}


\bibitem[Wang et~al\mbox{.}(2016)]%
        {DBLP:conf/icwsm/WangSZZ16}
\bibfield{author}{\bibinfo{person}{Gang Wang}, \bibinfo{person}{Sarita~Yardi
  Schoenebeck}, \bibinfo{person}{Haitao Zheng}, {and} \bibinfo{person}{Ben~Y.
  Zhao}.} \bibinfo{year}{2016}\natexlab{}.
\newblock \showarticletitle{"Will Check-in for Badges": Understanding Bias and
  Misbehavior on Location-Based Social Networks}. In
  \bibinfo{booktitle}{\emph{Tenth International Conference on Web and Social
  Media}}. \bibinfo{publisher}{{AAAI} Press}, \bibinfo{pages}{417--426}.
\newblock
\href{https://doi.org/10.1609/icwsm.v10i1.14718}{doi:\nolinkurl{10.1609/icwsm.v10i1.14718}}


\bibitem[Wang et~al\mbox{.}(2019)]%
        {DBLP:conf/sigir/Wang0WFC19}
\bibfield{author}{\bibinfo{person}{Xiang Wang}, \bibinfo{person}{Xiangnan He},
  \bibinfo{person}{Meng Wang}, \bibinfo{person}{Fuli Feng}, {and}
  \bibinfo{person}{Tat-Seng Chua}.} \bibinfo{year}{2019}\natexlab{}.
\newblock \showarticletitle{Neural Graph Collaborative Filtering}. In
  \bibinfo{booktitle}{\emph{42nd International ACM SIGIR Conference on Research
  and Development in Information Retrieval}}
  \emph{(\bibinfo{series}{{SIGIR'19}})},
  \bibfield{editor}{\bibinfo{person}{Benjamin Piwowarski}, \bibinfo{person}{Max
  Chevalier}, \bibinfo{person}{{\'{E}}ric Gaussier}, \bibinfo{person}{Yoelle
  Maarek}, \bibinfo{person}{Jian{-}Yun Nie}, {and} \bibinfo{person}{Falk
  Scholer}} (Eds.). \bibinfo{publisher}{{ACM}}, \bibinfo{pages}{165--174}.
\newblock
\href{https://doi.org/10.1145/3331184.3331267}{doi:\nolinkurl{10.1145/3331184.3331267}}


\bibitem[Wang et~al\mbox{.}(2025a)]%
        {DBLP:conf/recsys/WangHJ25}
\bibfield{author}{\bibinfo{person}{Zehui Wang}, \bibinfo{person}{Wolfram
  Höpken}, {and} \bibinfo{person}{Dietmar Jannach}.}
  \bibinfo{year}{2025}\natexlab{a}.
\newblock \showarticletitle{Beyond Visit Trajectories: Enhancing {POI}
  Recommendation via LLM-Augmented Text and Image Representations}. In
  \bibinfo{booktitle}{\emph{19th ACM Conference on Recommender Systems}}
  \emph{(\bibinfo{series}{{RecSys'25}})},
  \bibfield{editor}{\bibinfo{person}{M{\'{a}}ria Bielikov{\'{a}}},
  \bibinfo{person}{Pavel Kord{\'{\i}}k}, \bibinfo{person}{Markus Schedl},
  \bibinfo{person}{Marco de~Gemmis}, \bibinfo{person}{Sole Pera},
  \bibinfo{person}{Rodrigo Alves}, \bibinfo{person}{Olivier Jeunen}, {and}
  \bibinfo{person}{Vito Ostuni}} (Eds.). \bibinfo{publisher}{{ACM}},
  \bibinfo{pages}{521--526}.
\newblock
\href{https://doi.org/10.1145/3705328.3748014}{doi:\nolinkurl{10.1145/3705328.3748014}}


\bibitem[Wang et~al\mbox{.}(2025b)]%
        {DBLP:journals/jitt/WangHJ25}
\bibfield{author}{\bibinfo{person}{Zehui Wang}, \bibinfo{person}{Wolfram
  Höpken}, {and} \bibinfo{person}{Dietmar Jannach}.}
  \bibinfo{year}{2025}\natexlab{b}.
\newblock \showarticletitle{A survey on point-of-interest recommendations
  leveraging heterogeneous data}.
\newblock \bibinfo{journal}{\emph{Information Technology \& Tourism}}
  \bibinfo{volume}{27}, \bibinfo{number}{1} (\bibinfo{date}{Jan.}
  \bibinfo{year}{2025}), \bibinfo{pages}{29--73}.
\newblock
\showISSN{1943-4294}
\href{https://doi.org/10.1007/s40558-024-00301-3}{doi:\nolinkurl{10.1007/s40558-024-00301-3}}


\bibitem[Williams(2023)]%
        {Williams2023iNaturalist}
\bibfield{author}{\bibinfo{person}{Logan Williams}.}
  \bibinfo{year}{2023}\natexlab{}.
\newblock \bibinfo{title}{i{N}aturalist observations: ``locals'' and
  ``tourists''}.
\newblock \bibinfo{howpublished}{Blog post}.
\newblock
\urldef\tempurl%
\url{https://exclav.es/2023/03/22/inaturalist-observations-locals-and-tourists/}
\showURL{%
\tempurl}


\bibitem[Wu et~al\mbox{.}(2026)]%
        {DBLP:conf/um/WuSWZZO26}
\bibfield{author}{\bibinfo{person}{Ziqing Wu}, \bibinfo{person}{Zhu Sun},
  \bibinfo{person}{Dongxia Wang}, \bibinfo{person}{Lu Zhang},
  \bibinfo{person}{Jie Zhang}, {and} \bibinfo{person}{Yew~Soon Ong}.}
  \bibinfo{year}{2026}\natexlab{}.
\newblock \showarticletitle{{MRP-LLM:} Multitask Reflective Large Language
  Models for Privacy-Preserving Next {POI} Recommendation}. In
  \bibinfo{booktitle}{\emph{34th ACM Conference on User Modeling, Adaptation
  and Personalization}} \emph{(\bibinfo{series}{{UMAP'26}})}.
  \bibinfo{publisher}{{ACM}}, \bibinfo{pages}{166--174}.
\newblock
\href{https://doi.org/10.1145/3774935.3806151}{doi:\nolinkurl{10.1145/3774935.3806151}}


\bibitem[Xu et~al\mbox{.}(2024)]%
        {DBLP:conf/www/XuCZC24}
\bibfield{author}{\bibinfo{person}{Yang Xu}, \bibinfo{person}{Gao Cong},
  \bibinfo{person}{Lei Zhu}, {and} \bibinfo{person}{Lizhen Cui}.}
  \bibinfo{year}{2024}\natexlab{}.
\newblock \showarticletitle{{MMPOI:} {A} Multi-Modal Content-Aware Framework
  for {POI} Recommendations}. In \bibinfo{booktitle}{\emph{ACM Web Conference
  2024}} \emph{(\bibinfo{series}{{WWW'24}})},
  \bibfield{editor}{\bibinfo{person}{Tat{-}Seng Chua},
  \bibinfo{person}{Chong{-}Wah Ngo}, \bibinfo{person}{Ravi Kumar},
  \bibinfo{person}{Hady~W. Lauw}, {and} \bibinfo{person}{Roy~Ka{-}Wei Lee}}
  (Eds.). \bibinfo{publisher}{{ACM}}, \bibinfo{pages}{3454--3463}.
\newblock
\href{https://doi.org/10.1145/3589334.3645449}{doi:\nolinkurl{10.1145/3589334.3645449}}


\bibitem[Yabe et~al\mbox{.}(2024)]%
        {DBLP:journals/ncs/YabeLTLGM24}
\bibfield{author}{\bibinfo{person}{Takahiro Yabe},
  \bibinfo{person}{Massimiliano Luca}, \bibinfo{person}{Kota Tsubouchi},
  \bibinfo{person}{Bruno Lepri}, \bibinfo{person}{Marta~C. Gonz{\'{a}}lez},
  {and} \bibinfo{person}{Esteban Moro}.} \bibinfo{year}{2024}\natexlab{}.
\newblock \showarticletitle{Enhancing human mobility research with open and
  standardized datasets}.
\newblock \bibinfo{journal}{\emph{Nature Computational Science}}
  \bibinfo{volume}{4}, \bibinfo{number}{7} (\bibinfo{year}{2024}),
  \bibinfo{pages}{469--472}.
\newblock
\href{https://doi.org/10.1038/s43588-024-00650-3}{doi:\nolinkurl{10.1038/s43588-024-00650-3}}


\bibitem[Yan et~al\mbox{.}(2023)]%
        {DBLP:conf/sigir/0003HLZM23}
\bibfield{author}{\bibinfo{person}{An Yan}, \bibinfo{person}{Zhankui He},
  \bibinfo{person}{Jiacheng Li}, \bibinfo{person}{Tianyang Zhang}, {and}
  \bibinfo{person}{Julian~John McAuley}.} \bibinfo{year}{2023}\natexlab{}.
\newblock \showarticletitle{Personalized Showcases: Generating Multi-Modal
  Explanations for Recommendations}. In \bibinfo{booktitle}{\emph{46th
  International ACM SIGIR Conference on Research and Development in Information
  Retrieval}}. \bibinfo{publisher}{{ACM}}, \bibinfo{pages}{2251--2255}.
\newblock
\href{https://doi.org/10.1145/3539618.3592036}{doi:\nolinkurl{10.1145/3539618.3592036}}


\bibitem[Yang et~al\mbox{.}(2016)]%
        {DBLP:journals/tist/YangZQ16}
\bibfield{author}{\bibinfo{person}{Dingqi Yang}, \bibinfo{person}{Daqing
  Zhang}, {and} \bibinfo{person}{Bingqing Qu}.}
  \bibinfo{year}{2016}\natexlab{}.
\newblock \showarticletitle{Participatory Cultural Mapping Based on Collective
  Behavior Data in Location-Based Social Networks}.
\newblock \bibinfo{journal}{\emph{ACM Transactions on Intelligent Systems and
  Technology}} \bibinfo{volume}{7}, \bibinfo{number}{3} (\bibinfo{year}{2016}),
  \bibinfo{pages}{30:1--30:23}.
\newblock
\href{https://doi.org/10.1145/2814575}{doi:\nolinkurl{10.1145/2814575}}


\bibitem[Yuan et~al\mbox{.}(2013)]%
        {DBLP:conf/sigir/YuanCMSM13}
\bibfield{author}{\bibinfo{person}{Quan Yuan}, \bibinfo{person}{Gao Cong},
  \bibinfo{person}{Zongyang Ma}, \bibinfo{person}{Aixin Sun}, {and}
  \bibinfo{person}{Nadia Magnenat{-}Thalmann}.}
  \bibinfo{year}{2013}\natexlab{}.
\newblock \showarticletitle{Time-aware point-of-interest recommendation}. In
  \bibinfo{booktitle}{\emph{36th International {ACM} {SIGIR} Conference on
  Research and Development in Information Retrieval}},
  \bibfield{editor}{\bibinfo{person}{Gareth J.~F. Jones},
  \bibinfo{person}{Paraic Sheridan}, \bibinfo{person}{Diane Kelly},
  \bibinfo{person}{Maarten de~Rijke}, {and} \bibinfo{person}{Tetsuya Sakai}}
  (Eds.). \bibinfo{publisher}{{ACM}}, \bibinfo{pages}{363--372}.
\newblock
\href{https://doi.org/10.1145/2484028.2484030}{doi:\nolinkurl{10.1145/2484028.2484030}}


\bibitem[Zhang et~al\mbox{.}(2026)]%
        {10.1145/3811405}
\bibfield{author}{\bibinfo{person}{Qianru Zhang}, \bibinfo{person}{Honggang
  Wen}, \bibinfo{person}{Wei Yuan}, \bibinfo{person}{Crystal Chen},
  \bibinfo{person}{Menglin Yang}, \bibinfo{person}{Siu-Ming Yiu}, {and}
  \bibinfo{person}{Hongzhi Yin}.} \bibinfo{year}{2026}\natexlab{}.
\newblock \showarticletitle{HMamba: Hyperbolic Mamba for Sequential
  Recommendation}.
\newblock \bibinfo{journal}{\emph{ACM Trans. Inf. Syst.}} \bibinfo{volume}{44},
  \bibinfo{number}{5}, Article \bibinfo{articleno}{106} (\bibinfo{date}{May}
  \bibinfo{year}{2026}), \bibinfo{numpages}{27}~pages.
\newblock
\showISSN{1046-8188}
\href{https://doi.org/10.1145/3811405}{doi:\nolinkurl{10.1145/3811405}}


\bibitem[Z{\"{u}}fle et~al\mbox{.}(2024)]%
        {DBLP:journals/tsas/ZuflePWCKAKHD24}
\bibfield{author}{\bibinfo{person}{Andreas Z{\"{u}}fle},
  \bibinfo{person}{Dieter Pfoser}, \bibinfo{person}{Carola Wenk},
  \bibinfo{person}{Andrew~T. Crooks}, \bibinfo{person}{Hamdi Kavak},
  \bibinfo{person}{Taylor Anderson}, \bibinfo{person}{Joon{-}Seok Kim},
  \bibinfo{person}{Nathan Holt}, {and} \bibinfo{person}{Andrew Diantonio}.}
  \bibinfo{year}{2024}\natexlab{}.
\newblock \showarticletitle{In Silico Human Mobility Data Science: Leveraging
  Massive Simulated Mobility Data (Vision Paper)}.
\newblock \bibinfo{journal}{\emph{ACM Transactions on Spatial Algorithms and
  Systems}} \bibinfo{volume}{10}, \bibinfo{number}{2} (\bibinfo{year}{2024}),
  \bibinfo{pages}{13}.
\newblock
\href{https://doi.org/10.1145/3672557}{doi:\nolinkurl{10.1145/3672557}}


\end{thebibliography}
